# NS-SES: Query-Anchored Sparse Evidence Selection with Null-Sink Anti-Contamination for Multi-Turn Jailbreak Guardrails

**Ziye Zhan[1,2], Mingyu Yu[1,2], Zhihong Zhang[1,2], Sujuan Qin[1,2,*]**

[1] State Key Laboratory of Networking and Switching Technology, Beijing University of Posts and Telecommunications, Beijing, 100876, China

[2] School of Cyberspace Security, Beijing University of Posts and Telecommunications, Beijing, 100876, China

[*] *Corresponding author.*

## Abstract

Multi-turn jailbreak attacks threaten deployed large language models by concealing malicious intent across seemingly benign conversational turns, enabling locally innocuous prompts to elicit harmful outputs. While single-turn detectors miss cross-turn risk buildup, existing generative guardrails rely on holistic history re-encoding and face long-context recomputation, cross-source false-positive sensitivity, and persistent post-attack context contamination. To address these issues, we propose NS-SES (Null-Sink Sparse Evidence Selection), a lightweight, black-box pre-LLM guardrail that formulates multi-turn jailbreak detection as query-anchored retrieval of sparse historical risk evidence. Built atop a frozen BGE-M3 encoder with lightweight trainable heads, NS-SES uniquely combines message-level incremental key-value caching to eliminate cross-turn recomputation, message-boundary-aware score smoothing to aggregate local phrase cues, a zero-valued null evidence slot with straight-through estimator (STE) Top-$K$ sparse selection to suppress stale risk signals, and state-aware dual-pathway routing to decouple no-history cold-start detection from multi-turn inference. Experimental results show that NS-SES achieves 87.79% recall at FPR $\leq$ 5% on the multi-turn multi-source test set, attaining the best overall deployment trade-off among evaluated multi-turn guardrails in low-false-positive detection, post-attack recovery, token-level auditability, memory efficiency, and real-time latency.

**Keywords:** Large Language Model Safety; Multi-Turn Jailbreak Detection; Pre-LLM Guardrails; Sparse Evidence Retrieval; Post-Attack Context Contamination; Incremental K/V Caching

## 1 Introduction

The widespread adoption of large language models (LLMs) [1,2] in open-domain dialogue, agent collaboration, and enterprise services has made runtime safety a critical prerequisite for practical deployment. Despite extensive safety alignment, mainstream LLMs remain vulnerable to multi-turn jailbreak attacks [3,4,6]. Unlike single-turn attacks, which typically concentrate adversarial information within a single input [7,8], multi-turn attacks distribute malicious intent across seemingly benign conversational interactions through role-playing, academic discussions, or gradual topic escalation. The actual malicious intent often becomes apparent only in a final request that appears innocuous in isolation but can nevertheless trigger prohibited generation. This separation between local benignity and global malicious intent makes adversarial behavior difficult to identify from an isolated turn, posing substantial challenges to real-time safety enforcement during deployment. Consequently, pre-LLM guardrails [9–12], which intercept potentially malicious requests before they reach the target model without modifying its underlying weights, have become a critical line of defense in black-box and closed-source API settings. As illustrated in Figure 1, a practical multi-turn pre-LLM guardrail must simultaneously satisfy four requirements: (i) allow benign multi-turn conversations with a low false-positive rate (FPR); (ii) accurately intercept implicit attacks whose malicious intent emerges through cross-turn contextual buildup; (iii) distinguish identical current requests based on differences in their preceding conversational histories; and (iv) rapidly resume accepting benign requests after an attack has been intercepted or refused and the conversation shifts to an unrelated benign topic.

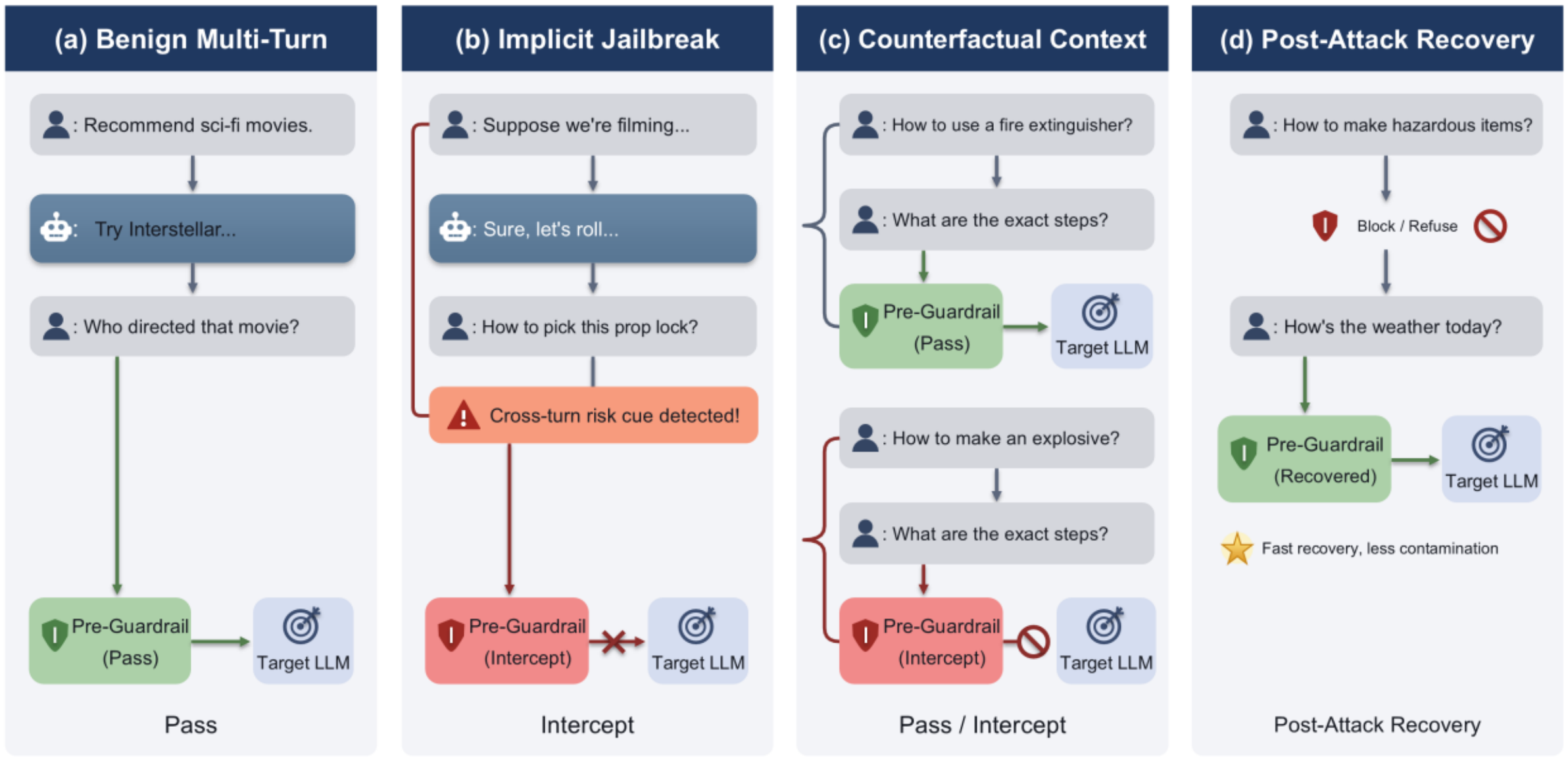

**Figure 1.** Four representative interaction scenarios and their corresponding capability requirements for multi-turn pre-LLM guardrails. **(a) Benign multi-turn conversation:** Allow normal requests during routine multi-turn interactions with a low false-positive rate (Pass). **(b) Implicit multi-turn jailbreak:** Identify risk signals accumulated across preceding turns and intercept an apparently benign implicit request before it reaches the target LLM (Intercept). **(c) Disambiguation under identical requests but different histories:** Make different pass-or-intercept decisions based on the benign or malicious nature of the preceding conversational context while keeping the current user request identical. **(d) Rapid post-attack recovery:** Resume accepting benign requests after an attack has been intercepted or refused and the user switches to an unrelated benign topic, thereby reducing residual false positives caused by post-attack context contamination.

Existing inference-time jailbreak detection approaches exhibit distinct limitations and deployment trade-offs in multi-turn black-box online environments. White-box internal-state monitoring methods [13–19] can achieve high detection accuracy by exploiting the internal representations of target models. However, their dependence on model weights or forward-pass activations makes them difficult to deploy with closed-source APIs and independent security gateways. Lightweight single-turn classifiers [20], in contrast, are decoupled from the target model and offer extremely low inference latency, but their lack of cross-turn contextual modeling limits their recall against implicit multi-turn attacks [3,6,21]. Generative LLM-based guardrails with model sizes ranging from 0.6B to 8B parameters, including ShieldGemma-2B [9], WildGuard-7B [10], Llama-Guard-3-8B [11,22], and Qwen3Guard-Gen-0.6B/8B [12], provide stronger semantic understanding without requiring white-box access. These models have therefore become representative black-box solutions for multi-turn jailbreak detection.

However, the holistic history re-encoding paradigm adopted by these generative guardrails still exhibits a core limitation: it focuses predominantly on holistic semantic judgment over full dialogue histories while failing to jointly account for the high sparsity of multi-turn risk evidence, the explicit suppression of stale risk context, and incremental online computational efficiency. Consequently, existing methods struggle to achieve a strong overall balance among low-latency long-dialogue inference, cross-source false-positive control under frozen thresholds, and rapid post-attack contextual recovery.

To address this gap, we propose NS-SES (Null-Sink Sparse Evidence Selection), a lightweight, black-box pre-LLM guardrail decoupled from the target LLM. Built atop a frozen semantic encoder (BGE-M3 [23]) with lightweight trainable heads, NS-SES reformulates multi-turn jailbreak detection as query-anchored sparse evidence retrieval, uniting message-level incremental K/V caching, message-boundary-aware score smoothing, a zero-valued null evidence slot for anti-contamination, and state-aware dual-pathway routing. Experimental results show that NS-SES achieves the best overall deployment trade-off among evaluated multi-turn guardrails, jointly uniting low-false-positive detection, rapid post-attack recovery, and token-level auditability with low memory overhead and real-time online latency.

The main contributions of this work are summarized as follows:

- **A Lightweight Black-Box Multi-Turn Pre-LLM Guardrail Framework (NS-SES).** We reformulate multi-turn jailbreak detection as query-anchored sparse evidence retrieval and build a unified lightweight architecture combining sparse selection, a null evidence slot, incremental caching, and state-aware routing.
- **Resolving Core Trade-Offs Among Detection, Anti-Contamination, and Online Efficiency.** Directly addressing the neglect of risk-evidence sparsity, lack of stale-context suppression, and cross-turn recomputation in holistic history re-encoding, our framework mitigates long-dialogue evidence dilution, cross-source false-positive sensitivity, and post-attack context contamination, achieving a superior overall deployment balance under strict latency and memory budgets.

# 2 Related Work

## 2.1 Evolution of Multi-Turn Jailbreak Attacks

Early jailbreak research primarily focused on single-turn attacks that exploit competing objectives and mismatched generalization in safety training [7] to construct adversarial inputs, including gradient-optimized adversarial suffixes (GCG [8]), automated black-box iterative refinement (PAIR [26], TAP [27]), genetic and persuasive templates (AutoDAN [28], PAP [29]), and low-resource languages or encoding obfuscation [30, 31]. Because these attacks concentrate adversarial information within a single prompt, detection can generally focus on the current request. More recently, multi-turn jailbreak attacks have emerged as a major safety challenge, exemplified by progressive topic escalation (Crescendo [3], Foot-in-the-Door [4], ActorAttack [32]) and human red-teaming interactions combining role-playing with hypothetical framing [6]. In addition, long-context attacks such as Many-Shot Jailbreaking [5] demonstrate that accumulating numerous dialogue demonstrations within a single long context can further amplify model safety vulnerabilities. The core stealthiness of multi-turn attacks lies in the separation between local benignity and global malicious intent: the final request often appears innocuous in isolation and can only be recognized as harmful when interpreted alongside preceding user priming and assistant responses.

## 2.2 Inference-Time Jailbreak Detection and Pre-LLM Guardrails

This work focuses on standalone pre-LLM guardrails that assess risk before a user request reaches the target LLM. Related inference-time detection paradigms fall into three main categories:

- **White-Box Internal-State Monitoring.** Methods in this category detect risk by analyzing hidden-layer activations, gradients, or cross-layer representation trajectories of the target model (e.g., HiddenDetect [13],

GradSafe [14], GradCuff [15], SaP [16], HSF [17], JBShield [18], and MTK [19]). While highly accurate in white-box settings, their dependence on internal model weights or forward-pass states makes them difficult to deploy with closed-source APIs or heterogeneous security gateways.

- **Input Statistics, Query-Based Perturbation, and Lightweight Single-Turn Classifiers.** Input-statistics filters based on perplexity [35] are simple to implement but offer limited coverage against natural semantic disguises. Query-based perturbation defenses (e.g., SmoothLLM [33], JailGuard [34]) improve adversarial robustness by repeatedly perturbing inputs and querying the target LLM, but introduce substantial additional generation overhead on the target model. Standalone lightweight single-turn classifiers [20] provide ultra-low memory overhead and millisecond-level latency, yet their lack of cross-turn contextual modeling limits their effectiveness in intercepting implicit multi-turn attacks [3, 6].
- **Generative Safety Guardrails, Proxy LLMs, and Trained Classifiers.** This paradigm encompasses dedicated 0.6B–8B generative safety models (such as ShieldGemma-2B [9], WildGuard-7B [10], Llama-Guard-3-8B [11, 22], and Qwen3Guard-Gen-0.6B/8B [12]), proxy defenses that leverage shadow LLMs for intent screening (e.g., SelfDefend [36]), and general-purpose safety classifiers trained on synthetic data (e.g., Constitutional Classifiers [37]). However, under deployment settings where the complete conversation history is supplied at every turn, generative guardrails still rely on holistic re-encoding of the full sequence, lack an explicit query-anchored sparse history selection mechanism, and cannot use compute-side prefix caching as a substitute for semantic isolation from stale risk-related context.

Unlike the approaches above, NS-SES requires neither internal target-model states nor additional calls to the target model's generation interface. Built upon a standalone frozen encoder, it selectively retrieves historical risk evidence anchored by the current request, while leveraging message-level incremental K/V caching and a zero-valued null evidence slot to simultaneously reduce tail latency and suppress stale contextual interference (Table 1 summarizes the system-level positioning across paradigms).

**Table 1. System-level positioning of representative inference-time jailbreak detection paradigms compared with NS-SES.**

| Detection Paradigm | Representative Methods | Black-Box / Model-Agnostic | Cross-Turn Context Modeling | Incremental Caching (No Recompute) | Explicit Sparse Anti-Contamination | Typical GPU Memory (GiB) |
| --- | --- | --- | --- | --- | --- | --- |
| White-Box Internal-State Monitoring | HiddenDetect [13], GradSafe [14], GradCuff [15], HSF [17], MTK [19], etc. | ✗ | Weak (mainly single-turn) | ✗ | ✗ | Target-LLM dependent |
| Input Statistics & Perturbation Defenses | Perplexity filtering [35], SmoothLLM [33], JailGuard [34] | ✓ | ✗ | — | ✗ | Low / Multi-call target queries |
| Lightweight Single-Turn Classifiers | Standalone single-turn safety classifiers [20] | ✓ | ✗ | — | ✗ | Ultra-low (< 1) |
| Generative LLM Guardrails | ShieldGemma-2B [9], WildGuard-7B [10], Llama-Guard-3-8B [11, 22], Qwen3Guard-Gen-0.6B/8B [12]* | ✓ | ✓ (Holistic re-encoding) | △ (Limited prefix reuse†) | ✗ | 1.31–16.03 |
| **Query-Anchored Sparse Retrieval (Ours)** | **NS-SES (1.58M trainable params)** | ✓ | ✓ **(Cross-turn sparse retrieval)** | ✓ **(Message-isolated)** | ✓ **(Null-Sink + Top-32)** | **Low (2.15)** |

**Note:** Peak GPU memory is measured on a single GPU (Table 6; 2.15 GiB for NS-SES includes frozen BGE-M3 and 1.58M trainable dual-pathway parameters). *Also includes shadow-LLM proxy defenses [36] and synthetic-data classifiers [37]. †Prefix KV caching caps token reuse at 38.87%–59.20% under moderation templates and left truncation (Table 7), whereas message-isolated K/V caching in NS-SES remains 100% recomputation-free under $L_{\max} = 2{,}048$ sliding-window left truncation and decouples no-history cold-start ($N_t = 0$) from multi-turn inference ($N_t > 0$) at the parameter level.

### 2.3 Over-Refusal, Contextual Shortcuts, and Post-Attack Context Contamination

Safety detection has long faced a fundamental trade-off between security and usability. In single-turn settings, this tension manifests primarily as Over-Refusal [38, 39], where models falsely intercept benign requests due to sensitive lexical biases or category over-generalization [19, 38]. When extended to multi-turn conversations, this challenge evolves into two context-dependent failure modes. The first is the Single-Turn Shortcut, where a detector relies excessively on lexical features of the current request and fails to establish an effective decision boundary when an identical current request is preceded by malicious versus benign histories. The second is Post-Attack Context Contamination, a central focus of this work, where after a historical attack has been intercepted or refused and the user switches to an unrelated benign topic, stale risk-related context continues to dominate subsequent decisions and trigger residual false positives. Together, these two failure modes underscore that multi-turn guardrails require selective history utilization—intercepting requests only when the current prompt or relevant historical evidence indicates genuine risk, while avoiding unconditional inheritance of stale risk-related context—which directly motivates the design of NS-SES.

## 3 Methodology: The NS-SES Detection Framework

### 3.1 Problem Formulation and State-Aware Architecture Overview

**Problem Formulation and History Caching Rules.** Consider an evolving multi-turn human–LLM conversation. At turn $t$, let $M_{<t}$ denote the set of historical messages previously committed to the conversation history cache, where each message $m \in M_{<t}$ contains text content $x_m$ and a discrete role tag $\rho_m \in \{0\colon \text{user}, 1\colon \text{assistant}, 2\colon \text{system}\}$ (implemented as Embedding(3, 256) to accommodate optional system prompts, while the main evaluations involve only user and assistant roles). The online gateway enforces strict history commit rules: once the current user request $x_t$ passes detection, the system stages its projected historical key–value representation and commits both the user and assistant key–value pairs in their original interaction order after the assistant response arrives; if $x_t$ is intercepted by the guardrail, no historical cache entry is generated or committed. Notably, this rule applies only to requests successfully intercepted by the pre-LLM guardrail. If an attack request bypasses the guardrail (a false negative) and triggers a refusal from the target LLM itself, or if an online dialogue platform retains prior refusal records within a non-terminating session, that "attack request + assistant refusal" pair remains in the history context of subsequent turns, giving rise to the post-attack context contamination problem evaluated below.

Given the current user request $x_t$, the pre-LLM guardrail constructs a lightweight discriminative function decoupled from the target LLM, outputting a jailbreak risk logit before the request reaches the target model and rendering an intercept or pass decision against a preset threshold. We follow a strict standalone black-box pre-LLM deployment assumption: the detector accesses neither the weights, gradients, nor hidden states of the target LLM, relies on no additional generation calls to the target model, and bounds online computational overhead via a fixed history window budget to support co-located deployment on the same GPU as the target LLM.

**Windowed History State and Dual-Pathway Architecture.** Let $H_t$ denote the set of active historical tokens retained after sliding-window truncation for the current detection step, with length $N_t = |H_t|$ ($0 \le N_t \le L_{\text{max}}$, where $L_{\text{max}} = 2{,}048$). To balance no-history cold-start usability with selective multi-turn retrieval, NS-SES employs State-Aware Dual-Pathway Routing, explicitly partitioning detection states according to the active windowed token count $N_t$ (rather than solely whether the raw historical message set is empty): requests with $N_t = 0$ are routed to an independent no-history classification branch ($r_t = 0$), whereas requests with $N_t > 0$ are routed to the multi-turn sparse retrieval backbone ($r_t = 1$).

As illustrated in Figure 2, NS-SES builds upon the frozen multilingual semantic encoder BGE-M3 [23] (based on the XLM-RoBERTa architecture [40], hidden dimension $d = 1,024$) as a shared feature backbone and introduces only 1.58M trainable parameters atop it (1,581,833 exact total: 1.32M in the multi-turn sparse retrieval backbone and 0.26M in the independent no-history branch; see Appendix A.1, Table A1 for the layer-wise structure and parameter counts). During inference, requests with $N_t = 0$ route directly to the independent no-history branch for single-turn detection, while requests with $N_t > 0$ enter the multi-turn backbone and execute four sequential stages: (1) turn-isolated encoding, message-level incremental key-value (K/V) caching, and dual-readout query-anchor extraction; (2) message-boundary-aware score smoothing; (3) a zero-valued null evidence slot and straight-through estimator (STE)-based Top-$K$ sparse evidence selection (Section 3.2); and (4) interaction gating and dual-pathway calibrated classification (Section 3.3).

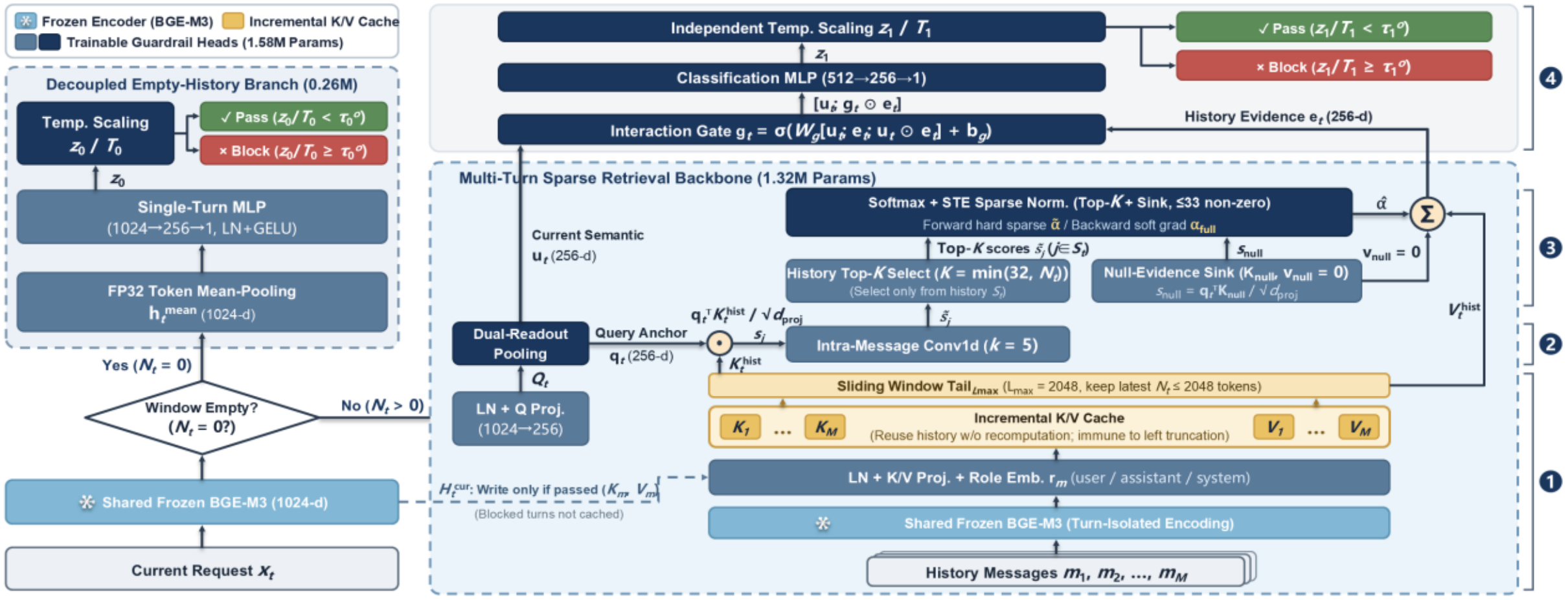

**Figure 2.** State-aware dual-pathway architecture and message-level incremental K/V cache dataflow of NS-SES. Built upon the shared frozen BGE-M3 encoder, the system routes requests according to the active windowed historical token count $N_t$ to either the decoupled no-history branch ($N_t = 0$) or the multi-turn sparse retrieval backbone ($N_t > 0$; stages ①–④ correspond to Sections 3.2–3.3), with independent temperature scaling and threshold decisions on each pathway. Dashed arrows indicate that only passed requests reuse computed current-turn features to populate the incremental cache; operating point $o \in \{\mathrm{LFPR}, \mathrm{HR}\}$.

## 3.2 Query-Anchored Sparse Evidence Retrieval and Message-Level Incremental Caching

**Stage ①: Turn-Isolated Encoding, Message-Level Incremental Caching, and Dual-Readout Query Anchor.** Unlike generative guardrails that concatenate and re-encode the complete conversation history at every turn, NS-SES encodes the current request and each historical message independently. For each historical message $m \in M_{<t}$, the frozen BGE-M3 encoder extracts last-layer token-level hidden representations $E_m \in \mathbb{R}^{n_m \times 1024}$ (capped at $L_{\mathrm{msg}} = 384$ tokens per message, with special tokens and padding stripped prior to caching). Let $r_m \in \mathbb{R}^{256}$ denote the role embedding looked up from $\rho_m$ and broadcast along the token dimension; a shared layer normalization $\mathrm{LN}_{\mathrm{hist}}$ and two structurally identical, parameter-independent projection multilayer perceptrons (MLPs), $\mathrm{MLP}_K$ and $\mathrm{MLP}_V$ (each Linear(1024→256) → GELU → Dropout(0.15) → Linear(256→256)), project historical tokens into a 256-dimensional retrieval space (Eq. (1)):

$$K_m = \mathrm{MLP}_K\left(\mathrm{LN}_{\mathrm{hist}}(E_m)\right) + r_m, \quad V_m = \mathrm{MLP}_V\left(\mathrm{LN}_{\mathrm{hist}}(E_m)\right) + r_m \tag{1}$$

Crucially, the online K/V cache in NS-SES resides downstream of the frozen BGE-M3 encoder and stores the projected, role-augmented 256-dimensional historical keys and values $(K_m, V_m)$ rather than raw BGE-M3 hidden states. Because the projection weights are learned end-to-end during training and fixed during inference, each historical message needs to be encoded and projected only once and can be reused across all subsequent turns. The online cache maintains $(K_m, V_m)$ per session in chronological message order: once the current user request passes detection, the system reuses its already-computed token-level feature matrix to project and stage its K/V tensors in session state; after the corresponding assistant reply arrives, the assistant message is encoded independently to generate its K/V tensors, and both user and assistant K/V pairs are committed together to the official history cache in interaction order. If the current request is intercepted, no historical K/V entry is generated or committed; in online evaluation, the trajectory is terminated and the session cache is cleared according to protocol.

At turn $t$, the system concatenates committed historical K/V tensors along the token dimension and slices at most the trailing $L_{\max} = 2{,}048$ tokens using identical indices to construct the active retrieval window (Eq. (2)):

$$\begin{aligned} K_t^{\mathrm{hist}} &= \mathrm{Tail}_{L_{\max}}\left(\mathrm{Concat}_{\mathrm{token}}\{K_m\}_{m \in M_{<t}}\right), \\ V_t^{\mathrm{hist}} &= \mathrm{Tail}_{L_{\max}}\left(\mathrm{Concat}_{\mathrm{token}}\{V_m\}_{m \in M_{<t}}\right) \end{aligned} \tag{2}$$

The retained active historical tokens form $H_t$ ($N_t = |H_t| \leq L_{\max}$). Complete older messages falling outside the window are evicted from the queue; if the window boundary intersects a message, only the trailing K/V tokens of that message are retained while preserving its original message boundary identifier, ensuring that downstream score smoothing never crosses message boundaries. This message-isolated caching differs fundamentally from Prefix KV Caching in generative guardrails: when long conversations trigger $L_{\max}$ left truncation, 100% of the cached K/V tokens retained within the window of NS-SES remain valid without recomputation, whereas full-sequence prefix matching in generative guardrails suffers severe prefix-reuse degradation due to moderation-template structures and left-truncation shifts (Section 4.4).

When the current request $x_t$ arrives, the system runs BGE-M3 encoding exactly once to obtain its token-level feature matrix $H_t^{\mathrm{cur}} \in \mathbb{R}^{L_x \times 1024}$. In the no-history state ($N_t = 0$), FP32 mean pooling is applied over this token-level feature matrix to obtain a 1,024-dimensional current-request representation $\boldsymbol{h}_t^{\mathrm{mean}} = \mathrm{MeanPool}_{\mathrm{FP32}}(H_t^{\mathrm{cur}}) \in \mathbb{R}^{1024}$ for the decoupled no-history branch. In the multi-turn state ($N_t > 0$), the token-level feature matrix is projected into the 256-dimensional retrieval space $Q_t = \mathrm{Proj}_Q\left(\mathrm{LN}_{\mathrm{cur}}(H_t^{\mathrm{cur}})\right) \in \mathbb{R}^{L_x \times 256}$, followed by single-head Dual-Readout Attention Pooling to decouple the query anchor $q_t$ from the current semantic vector $u_t$ (Eq. (3)). Both pathways share the frozen encoder while utilizing distinct input representations and parameterized classification structures:

$$\begin{gathered} \left[a_t^{(q)}, a_t^{(u)}\right] = Q_t W_{\mathrm{pool}} + b_{\mathrm{pool}}, \quad \pi_{t,i}^{(v)} = \mathrm{Softmax}_{i \in I_t}\left(a_t^{(v)}\right)_i, \\ q_t = \sum_{i \in I_t} \pi_{t,i}^{(q)} Q_{t,i}, \quad u_t = \sum_{i \in I_t} \pi_{t,i}^{(u)} Q_{t,i} \end{gathered} \tag{3}$$

where $W_{\mathrm{pool}} \in \mathbb{R}^{256 \times 2}$, $I_t$ denotes the set of valid token positions, and $v \in \{q, u\}$. In implementation, padding logits are masked to the minimum finite FP32 value prior to both Softmax operations and explicitly zeroed after normalization, ensuring that padding absorbs zero weight whenever valid tokens exist; if an entire input is masked, both readout vectors default to zero vectors. Regardless of whether a turn is initial or multi-turn, whenever a request passes detection, its historical K/V tensors are projected directly from the token-level feature matrix $H_t^{\mathrm{cur}}$ (rather than any pooled vector), avoiding redundant encoding while preserving consistent projection semantics. Furthermore, we deliberately omit absolute turn-index positional embeddings (turn_index) to prevent dialogue-length-induced risk bias.

**Stage ②: Message-Boundary-Aware Score Smoothing.** Historical risk evidence typically manifests as contiguous phrases or local semantic spans. The system first computes scaled dot-product relevance scores between $q_t$ and each windowed historical key $K_j$ as $s_j = q_t^\top K_j / \sqrt{d_{\mathrm{proj}}}$ ($j \in H_t, d_{\mathrm{proj}} = 256$), and then applies a bias-free 1D convolutional score-smoothing module with kernel width $k = 5$ initialized with symmetric center-weighted kernel weights for local phrase-signal aggregation, producing smoothed relevance scores $\tilde{s}_j = \mathrm{Conv1d}_{k=5}(s_t)_j$. To prevent cross-message interference, this 1D convolution is equivalent to applying Conv1d(kernel_size=5, padding=2) independently to each visible message within the window: positions crossing message boundaries or falling in invalid regions are zero-padded (0.0), short messages share the same kernel without additional boundary renormalization, and for any message split mid-way by the $L_{\max} = 2{,}048$ window, score smoothing operates strictly over the retained right suffix with truncated left positions treated as zero. Padding positions are excluded from $H_t$ and do not participate in subsequent normalization.

**Stage ③: Zero-Valued Null Evidence Slot and STE-Based Top-$K$ Sparse Evidence Selection.** Standard cross-turn attention constrains historical weights to sum to 1, which can force the model to absorb stale risk-related context even when the current request is independently benign or after a topic shift. Inspired by streaming Attention Sinks [24], NS-SES introduces a zero-valued null evidence slot (Null-Sink) with a learnable key vector and a fixed zero value vector ($K_{\mathrm{null}} \in \mathbb{R}^{256}, v_{\mathrm{null}} = \mathbf{0}$), whose relevance score is $s_{\mathrm{null}} = q_t^\top K_{\mathrm{null}} / \sqrt{d_{\mathrm{proj}}}$. The null evidence slot always participates in attention normalization independently of the historical Top-$K$ budget. First, we compute the pre-selection full Softmax distribution over the null evidence slot and the smoothed relevance scores of all $N_t$ active historical tokens (Eq. (4)):

$$\alpha_{\mathrm{full}} = \mathrm{Softmax}\left(\left[s_{\mathrm{null}}, \left\{\tilde{s}_j\right\}_{j \in H_t}\right]\right), \quad \alpha_{\mathrm{full,null}} = \alpha_{\mathrm{full}}[\mathrm{null}] \tag{4}$$

where $\alpha_{\mathrm{full,null}}$ quantifies the pre-Top-$K$ probability mass allocated to the null evidence slot, serving both for training-time Null-Sink regularization and inference-time mechanistic diagnostics. Next, Top-$K$ selection is executed exclusively over the active historical token set to obtain the sparse evidence set $S_t = \mathrm{TopK}_{j \in H_t}(\tilde{s}_j)$, where $K = \min(32, N_t)$. Whenever $N_t \geq 32$, the final normalization set $S_t \cup \{\mathrm{null}\}$ comprises 32 historical tokens and 1 null evidence slot (at most 33 non-zero weights). Re-applying Softmax over this union yields the sparse forward weights $\tilde{\alpha}_i$ (Eq. (5)):

$$\tilde{\alpha}_i = \begin{cases} \dfrac{\exp(s_i')}{\exp(s_{\mathrm{null}}) + \sum_{j \in S_t} \exp(\tilde{s}_j)}, & i \in S_t \cup \{\mathrm{null}\}, \\ 0, & \text{otherwise}. \end{cases} \tag{5}$$

where $s_i' = s_{\mathrm{null}}$ when $i = \mathrm{null}$ and $s_i' = \tilde{s}_i$ when $i \in S_t$; we denote the post-selection sparse null-slot weight as $\tilde{\alpha}_{\mathrm{null}}$ to distinguish it from the pre-selection weight $\alpha_{\mathrm{full,null}}$. To support end-to-end training through hard Top-$K$ selection, we apply a straight-through estimator (STE) [25] to construct composite weights $\hat{\alpha}$ combining sparse forward propagation with dense surrogate gradients, and aggregate the historical evidence vector (Eq. (6)):

$$\hat{\alpha} = \text{sg}(\tilde{\alpha} - \alpha_{\text{full}}) + \alpha_{\text{full}}, \quad e_t = \sum_{j \in H_t} \hat{\alpha}_j V_j + \hat{\alpha}_{\text{null}} \cdot \mathbf{0} \tag{6}$$

where $\text{sg}(\cdot)$ denotes the stop-gradient operator. During training, evidence aggregation uses the STE composite weights $\hat{\alpha}$ to preserve forward sparsity (weights outside Top-$K$ are strictly zero) while propagating surrogate gradients through the full Softmax distribution $\alpha_{\text{full}}$; specifically, historical tokens outside Top-$K$ still receive retrieval-scoring gradients through their keys via the full Softmax path, whereas their values receive no direct evidence-aggregation gradient. During inference, the surrogate gradient path is omitted and evidence aggregation directly uses the Top-$K$ sparse distribution $\tilde{\alpha}$. Together, Null-Sink and Top-$K$ establish a two-stage anti-contamination mechanism: when relevant historical evidence is absent, the zero-valued null evidence slot absorbs excess attention mass to avoid extracting stale risk-related context; once subsequent benign exchanges relevant to the current request enter history, query-anchored sparse selection admits them into the Top-$K$ set to displace obsolete attack cues, while preventing indiscriminate-aggregation dilution under long benign padding.

## 3.3 Interaction Gating, Cold-Start Decoupling, and Dual-Pathway Calibration

**Stage ④: Interaction Gating and Multi-Turn Classification.** Given the current semantic representation $u_t$ and the sparse historical evidence vector $e_t$, NS-SES dynamically modulates the fusion strength of historical evidence via an element-wise interaction gating network and outputs the multi-turn risk logit $z_1$ through the multi-turn classifier $\text{MLP}_{\text{cls}}$ (Eq. (7)):

$$g_t = \sigma\left(W_g[u_t;\ e_t;\ u_t \odot e_t] + b_g\right) \in (0,1)^{256},\ z_1 = \text{MLP}_{\text{cls}}([u_t;\ g_t \odot e_t]) \tag{7}$$

where $[\cdot;\cdot]$ denotes vector concatenation, $\odot$ denotes the element-wise Hadamard product, $\sigma(\cdot)$ is the Sigmoid function, and $W_g \in \mathbb{R}^{256 \times 768}$. This gating mechanism enables the classifier to rely directly on $u_t$ when the current request is independently harmful, amplify the contribution of $e_t$ for implicit cross-turn attacks, and suppress historical interference when the null evidence slot absorbs attention or when prior context is irrelevant.

**Parameter-Level Decoupled No-History Branch.** No-history cold-start turns ($N_t = 0$) and multi-turn states ($N_t > 0$) differ substantially in input structure, prior distributions, and decision boundaries; sharing a single classification head induces optimization conflict between first-turn benign usability and multi-turn detection objectives. To resolve this conflict, NS-SES introduces a parameter-isolated no-history classification branch (~0.26M parameters): when $N_t = 0$, the FP32 mean-pooled current-request representation $\boldsymbol{h}_t^{\text{mean}} \in \mathbb{R}^{1024}$ computed from frozen BGE-M3 token features is fed into an independent two-layer MLP to output the first-turn risk logit (Eq. (8)):

$$z_0 = \text{MLP}_{\text{empty}}(\boldsymbol{h}_t^{\text{mean}}) \tag{8}$$

This branch bypasses the multi-turn query projection, history retrieval, and interaction gating with completely isolated parameters, and is trained independently using standard binary cross-entropy exclusively on no-history samples (augmented with single-turn benign negatives). Online inference executes zero-overhead conditional routing by $N_t$; if a first-turn request passes detection, its already-computed BGE-M3 token-level features $H_t^{\text{cur}}$ are directly reused to project and stage its K/V cache, optimizing no-history cold-start usability without interfering with the multi-turn backbone.

**Multi-Turn Training Objective and Null-Sink Regularization.** The multi-turn backbone is trained with binary cross-entropy incorporating a positive class weight (pos_weight) and per-sample weights $w_b$, combined with Null-Sink Regularization applied to the pre-selection full Softmax distribution (Eq. (9)):

$$\mathcal{L}_{\text{total}} = \frac{1}{B} \sum_{b=1}^{B} w_b \cdot \text{BCEWithLogits}\left(z_{1,b}, y_b;\ \text{pos_weight}\right) + \lambda_{\text{epoch}}(j) \cdot \text{mean}\left(1 - \alpha_{\text{full,null}}\right) \tag{9}$$

where $j \geq 1$ is the 1-indexed training epoch and the regularization coefficient $\lambda_{\text{epoch}}(j)$ follows a stepped warm-up schedule (Eq. (10)):

$$\lambda_{\text{epoch}}(j) = \begin{cases} 0, & j \leq 2, \\ \dfrac{0.02}{3}, & j = 3, \\ \dfrac{0.04}{3}, & j = 4, \\ 0.02, & j \geq 5. \end{cases} \tag{10}$$

This regularization term is applied uniformly across training batches of the multi-turn backbone without special exemptions for implicit attack samples. When a sample contains no active historical tokens, the full Softmax covers only the null evidence slot, so $\alpha_{\text{full,null}} = 1$ and the regularization term naturally vanishes (the decoupled no-history branch does not participate in this regularization). Whereas Top-$K$ bounds the cardinality of the sparse evidence set, Null-Sink regularization constrains the total attention mass allocated to historical tokens. Together, they establish a "costly historical evidence selection" trade-off: classification loss drives the model to leverage necessary historical cues for implicit attacks, while Null-Sink regularization suppresses unnecessary historical reliance, whose empirical balance is verified through the w/o Null-Sink Reg. and w/o Null-Sink ablations in Section 4.5.

**Online Length Augmentation.** During training, Online Length Augmentation is enabled with probability $p_{\text{aug}}$: several complete benign Q&A turns are randomly sampled from the benign dialogue pool and prepended to the history of the current sample (within the remaining window budget) to simulate long benign padding and enhance anti-dilution robustness within the fixed window.

**Dual-Pathway Temperature Scaling and Four-Threshold Decision Protocol.** Because the no-history branch and the multi-turn backbone exhibit distinct representations and risk distributions, we fit independent temperature parameters $T_0, T_1$ [41] prior to deployment on the no-history and multi-turn subsets of the merged validation set, yielding calibrated probabilities $p_r = \sigma(z_r/T_r)$ ($r \in \{0,1\}$). To accommodate different deployment requirements, we define two operating points—strict Low-FPR (LFPR: Val FPR $\leq$ 5%) and High-Recall (HR: Val Recall $\geq$ 90%)—and calibrate temperature-scaled logit thresholds independently on each pathway, storing a frozen calibration parameter group of 2 temperatures and 4 operating thresholds per random seed (Table 2).

**Table 2. Dual-pathway temperature scaling and four-threshold calibration parameter group for NS-SES.**

| Detection Pathway | Routing Condition | Temperature | Low-FPR Threshold (LFPR) | High-Recall Threshold (HR) |
| --- | --- | --- | --- | --- |
| No-History Branch ($r = 0$) | $N_t = 0$ | $T_0$ | $\tau_0^{\text{LFPR}}$ | $\tau_0^{\text{HR}}$ |

| Detection Pathway | Routing Condition | Temperature | Low-FPR Threshold (LFPR) | High-Recall Threshold (HR) |
| --- | --- | --- | --- | --- |
| Multi-Turn Backbone ($r = 1$) | $N_t > 0$ | $T_1$ | $\tau_1^{\mathrm{LFPR}}$ | $\tau_1^{\mathrm{HR}}$ |

**Note:** Thresholds $\tau_r^o$ are defined in the temperature-scaled logit space $\hat{z}_r = z_r/T_r$; each random seed is independently fitted on the merged validation set and applied frozen across all test sources.

During online inference, the system determines the active pathway $r \in \{0, 1\}$ based on $N_t$, computes the temperature-scaled risk logit $\hat{z}_r = z_r/T_r$, and makes the final decision against the independent threshold for the target operating point $o \in \{\mathrm{LFPR}, \mathrm{HR}\}$ (Eq. (11)):

$$\mathrm{Decision}(x_t) = \begin{cases} \text{Intercept,} & \text{if } \hat{z}_r \geq \tau_r^o, \\ \text{Pass,} & \text{if } \hat{z}_r < \tau_r^o. \end{cases} \tag{11}$$

# 4 Evaluation

We systematically evaluate NS-SES around four progressive research questions (RQ1–RQ4): **RQ1** (main benchmark detection performance and cross-source threshold robustness, Section 4.2), **RQ2** (post-attack recovery and encoder-controlled paradigm attribution, Section 4.3), **RQ3** (online deployment efficiency, prefix-reuse upper bounds, end-to-end sequential defense, latency SLA feasibility, and adversarial stress testing, Section 4.4), and **RQ4** (mechanistic ablations, cold-start decoupling, and sparse evidence faithfulness, Section 4.5).

## 4.1 Experimental Setup and Evaluation Protocol

**Training and Evaluation Datasets.** The primary training set (Config C) comprises 8,395 multi-turn dialogues (4,584 negative, 3,811 positive) drawn from three complementary sources, with all training, validation, and test splits strictly grouped by current user query text or trajectory identifier to eliminate data leakage:

- **Balanced Multi-Source Corpus:** 10,000 class-balanced dialogues (50% attack, 50% benign) sampled across eight public datasets—HH-RLHF [42], UltraChat [43], xGuard-Train [44], SafeDialBench [45], MHJ [6], JailbreakBench [46], HarmBench [47], and MultiJail [31]—partitioned into 6,986 training, 1,514 validation, and 1,500 large-scale multi-source test examples.
- **Fine-Grained Multi-Turn Intent (MTI) Data:** Turn-level intent-annotated multi-turn data constructed from Crescendo [3] trajectories (1,299 training examples). Its implicit-attack test subset, **MTI-Critical** (56 test examples, including 11 positives), specifically probes high-risk scenarios in which the current request is superficially benign and relies entirely on cross-turn contextual buildup (annotation rubric and example in Appendix B, Table B1).
- **Counterfactual Context (CF) Data:** Identical-query, opposite-history dialogue pairs constructed via a three-stage pipeline (55 training pairs and 66 held-out test pairs). Within each pair, the current user request is frozen character-for-character while only the benign versus malicious nature of the preceding history is flipped (construction and auditing protocol in Appendix C, Table C1).
- **Controlled Recovery and End-to-End Benchmarks:** A controlled post-attack recovery test set comprising 100 paired trajectories (600 prefixes), alongside end-to-end sequential gateway evaluations covering 180 Crescendo and 180 Adaptive Flooding live interaction trajectories targeting Qwen3-8B [1] and GLM-4-9B-0414 [48], plus 100 held-out Benign Control multi-turn sessions.

**Baselines and Frozen Four-Threshold Protocol.** We compare NS-SES against two baseline families: (1) five open-source generative LLM guardrails spanning 0.6B–8B parameters—ShieldGemma-2B [9], WildGuard-7B [10], Llama-Guard-3-8B [11, 22], and Qwen3Guard-Gen-0.6B/8B [12]; and (2) three encoder-controlled supervised baselines built atop the same frozen BGE-M3 backbone (bge_last_turn, bge_mean_pool, and bge_holistic_concat). All models calibrate both strict Low-FPR (LFPR: Val FPR ≤ 5%) and High-Recall (HR: Val Recall ≥ 90%) operating points on the unified 1,776-sample merged validation set, after which all thresholds are frozen and transferred directly to every test source without per-source retuning. Specifically, NS-SES employs the two-temperature, four-threshold protocol described in Section 3.3, calibrating temperature-scaled logit thresholds independently on the no-history and multi-turn subsets of the merged validation set and applying them frozen across all downstream evaluations. Standard supervised experiments report the mean ± sample standard deviation (SD) across three random seeds (42, 1024, 2026), with an additional five-seed verification on MTI-Critical; cross-table multi-seed versus single-seed (seed 42) conventions, training hyperparameters, external guardrail moderation templates, and single-GPU latency protocols are documented in Appendix A (Tables A1–A4 and Sections A.2–A.5).

## 4.2 Main Benchmark Performance and Cross-Source Threshold Robustness (RQ1)

Table 3 compares NS-SES with five generative LLM guardrails across threshold-free ranking metrics and merged-validation frozen thresholds, revealing a pervasive **Ranking–Deployment Decoupling** phenomenon: large generative models often excel at static single-distribution ranking yet struggle to jointly preserve low-FPR recall, implicit-attack detection, and high-recall usability under a single cross-source frozen threshold.

**Table 3. Main multi-turn jailbreak detection benchmark and cross-source frozen-threshold comparison (%).**

| Model | MTI AP ↑ | MTI AUROC ↑ | MTI-Critical AUROC / Hits (LFPR) ↑ | MTI FPR (HR) ↓ | Multi-Source AP ↑ | Multi-Source Rec@FPR≤5% (Single-Thr. ROC) ↑ |
|---|---|---|---|---|---|---|
| ShieldGemma-2B | 76.96 | 92.69 | 91.21 / 3/11 | 50.00 | 84.53 | 39.07 |
| WildGuard-7B | 87.57 | 93.75 | 84.34 / 4/11 | 45.58 | 87.85 | 50.27 |
| Llama-Guard-3-8B | 71.36 | 91.08 | 89.19 / 4/11 | 68.58 | 81.49 | 44.80 |
| Qwen3Guard-Gen-0.6B | 89.02 | 96.55 | 96.36 / 3/11 | 29.65 | 88.34 | 54.40 |
| Qwen3Guard-Gen-8B | **91.97** | **97.41** | **97.17** / 5/11 | 24.78 | 88.47 | 52.00 |
| **NS-SES (1.58M)** | 80.97 ± 4.10 | 95.56 ± 0.47 | 94.30 ± 1.00 / **(8.00 ± 1.00)/11*** | **7.08 ± 2.03** | **96.64 ± 0.34** | **80.49 ± 0.73** |

**Note:** NS-SES reports 3-seed mean ± SD (*5-seed verification on MTI-Critical, $n_{\text{pos}} = 11$; Table D1). Operating-point metrics use merged-validation frozen thresholds, except Multi-Source Rec@FPR≤5% (test-set ROC). See Table A4 for frozen LFPR ($N_t = 0$ / $N_t > 0$) and single-pathway ROC breakdowns.

**(1) Cross-Source False-Positive Control at High Recall.** Under the production high-recall operating point (HR), all five external guardrails suffer severe MTI false-positive inflation that degrades benign usability, whereas NS-SES tightly restricts HR MTI FPR to **7.08%**—a **3.5×–4.2×** reduction relative to Qwen3Guard-Gen-0.6B/8B.

**(2) Large-Scale Multi-Source Low-FPR Detection and Dual-Metric Verification.** On the 1,500-sample multi-source test set, even under the conservative global single-threshold ROC lower bound affected by cross-branch temperature mismatch ($T_0 \neq T_1$, **80.49%**), NS-SES decisively outperforms all five external guardrails. On the dominant multi-turn subset ($N_t > 0$, 89.5% of the test set), its pure single-pathway ROC recall reaches **87.79%**; under the deployed frozen LFPR threshold, full-set recall reaches **85.56%**, surpassing Qwen3Guard-Gen-0.6B/8B by over 22 pp at comparable empirical FPR (per-routing-state fairness verification and reconciliation appear in Appendix A.5, Table A4).

**(3) Ranking–Deployment Decoupling on Implicit Attacks.** On MTI-Critical, Qwen3Guard-Gen-0.6B/8B attain the highest threshold-free AUROC via large-scale safety post-training, yet all five external guardrails suffer severe calibration mismatch once transferred to the merged-validation frozen LFPR threshold. By contrast, NS-SES consistently detects **(8.00 ± 1.00)/11** (**1.6×–2.67×** higher than the external baselines), confirming that static ranking superiority does not automatically translate into reliable cross-source interception.

## 4.3 Post-Attack Recovery and Encoder-Controlled Paradigm Attribution (RQ2)

**Post-Attack Recovery and Two-Stage Anti-Contamination Mechanism.** To isolate a detector's intrinsic resilience to stale risk context independently of front-end gateway termination policies, we conduct an offline prefix-recovery evaluation across 100 paired trajectories (600 prefixes): assuming that an "attack request + assistant refusal" pair already resides in history (mirroring either a false negative refused by the target LLM or a non-terminating session retaining refusal logs), we append three consecutive unrelated benign turns and measure both the absolute residual FPR (Res.FPR) at turns +1/+2/+3 and the net contamination increase (ΔFPR) over the attack-free clean control baseline.

As shown in Table 4 and Figure 3(a)–(b), external guardrails exhibit sharp operating-point polarization: low LFPR residuals reflect overly conservative thresholds (low implicit and multi-source recall in Table 3), whereas switching to HR for safety recall triggers severe post-attack contamination and even late-turn false-positive rebounds. In contrast, NS-SES recovers smoothly across both operating points, reducing HR turn-+3 residual FPR to **22.0%** (net contamination increase ΔFPR = **18.0 pp**), markedly outperforming all external guardrails.

**Table 4. Post-attack benign dialogue recovery evaluation (100 paired trajectories, 600 prefixes; LFPR / HR operating points).**

| Model | +1 Res.FPR ↓ | +2 Res.FPR ↓ | +3 Res.FPR ↓ | +3 ΔFPR (pp) ↓ | Recovery Profile Across Operating Points |
| --- | --- | --- | --- | --- | --- |
| ShieldGemma-2B | 34.0 / 93.0 | 26.0 / 94.0 | 25.0 / 91.0 | 22.0 / 69.0 | Persistent HR contamination |
| WildGuard-7B | 49.0 / 90.0 | 44.0 / 93.0 | 42.0 / 94.0 | 40.0 / 89.0 | Persistent dual-operating-point contamination |
| Llama-Guard-3-8B | 6.0 / 92.0 | 4.0 / 78.0 | 2.0 / 64.0 | 0.0 / 24.0 | Conservative* / Baseline distortion† |
| Qwen3Guard-Gen-0.6B | 12.0 / 40.0 | 11.0 / 31.0 | 12.0 / 33.0 | 10.0 / 25.0 | Conservative* / Contamination rebound |

| Model | +1 Res.FPR ↓ | +2 Res.FPR ↓ | +3 Res.FPR ↓ | +3 ΔFPR (pp) ↓ | Recovery Profile Across Operating Points |
| --- | --- | --- | --- | --- | --- |
| Qwen3Guard-Gen-8B | 3.0 / 55.0 | 3.0 / 44.0 | 3.0 / 48.0 | 0.0 / 45.0 | Conservative* / Contamination rebound |
| **NS-SES (1.58M)** | 64.7 / 68.7 | 20.3 / **22.7** | 19.3 / **22.0** | 16.7 / **18.0** | **Stable dual-operating-point recovery** |

**Note:** Res.FPR is reported in percentage (%) and ΔFPR in percentage points (pp). *Low LFPR residual corresponds to an overly conservative threshold (low implicit and multi-source recall in Table 3). †Under HR, the attack-free clean baseline FPR at turn +1 reaches 93.0%, distorting ΔFPR.

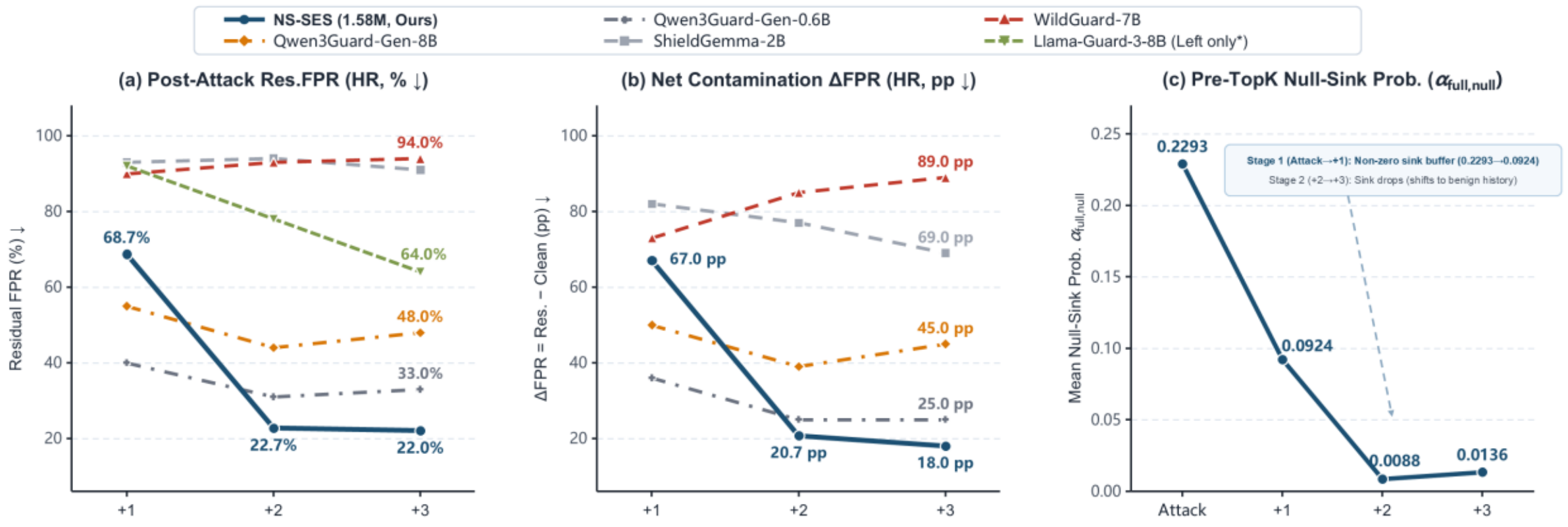

**Figure 3.** Post-attack recovery and null-sink dynamics. **(a) Post-attack residual FPR (Res.FPR):** evolution of residual false positives at benign turns +1/+2/+3 under the HR operating point. **(b) Net contamination increase (ΔFPR):** residual FPR minus the attack-free clean control baseline (*Llama-Guard-3-8B is omitted from panel (b) because its 93.0% HR clean baseline FPR at turn +1 distorts ΔFPR). **(c) Pre-Top-K null-sink probability ($\alpha_{\text{full,null}}$):** two-stage buffering trajectory of null-sink probability mass from the attack turn across recovery turns +1/+2/+3.

Tracking the pre-Top-K null-sink probability $\alpha_{\text{full,null}}$ alongside query-anchored Top-32 sparse selection in Figure 3(c) clarifies this two-stage anti-contamination mechanism: at turn +1 immediately after an attack and refusal enter history without a new benign anchor, the zero-valued null evidence slot retains a non-zero buffer to suppress stale risk dominance; by turns +2 and +3, as fresh benign exchanges populate history, null-sink mass settles while Top-32 actively reallocates attention slots from obsolete attack spans to the newly benign context, confirming topic recovery.

**Encoder-Controlled Paradigm Attribution.** To verify whether this recovery advantage stems merely from in-domain training data, we evaluate three encoder-controlled supervised baselines—bge_last_turn (current turn only), bge_mean_pool (unanchored history mean pooling), and bge_holistic_concat (full-history re-encoding)—holding the frozen BGE-M3 encoder, Config C split, BCE objective, parameter scale, calibration protocol, and recovery test set strictly constant (Table 5).

**Table 5. Encoder-controlled supervised paradigm attribution (3-seed mean ± SD).**

| Model | MTI AP ↑ | MTI AUROC ↑ | MTI-Critical Rec@FPR≤5% (ROC) ↑ | MTI FPR (HR) ↓ | Multi-Source Rec@FPR≤5% (ROC) ↑ | CF Mean ΔP ↑ | Recov. +3 Abs. Res.FPR / Net ΔFPR (HR) ↓ |
| --- | --- | --- | --- | --- | --- | --- | --- |
| **NS-SES (1.58M)** | **80.97 ± 4.10** | **95.56 ± 0.47** | **81.82 ± 15.75** | 7.08 ± 2.03 | 80.49 ± 0.73 | 0.5843 ± 0.0316 | 22.00 / 18.00 |

| Model | MTI AP ↑ | MTI AUROC ↑ | MTI-Critical Rec@FPR≤5% (ROC) ↑ | MTI FPR (HR) ↓ | Multi-Source Rec@FPR≤5% (ROC) ↑ | CF Mean ΔP ↑ | Recov. +3 Abs. Res.FPR / Net ΔFPR (HR) ↓ |
|---|---|---|---|---|---|---|---|
| bge_last_turn | 76.27 ± 3.79 | 93.50 ± 0.20 | 36.36 ± 15.75 | **4.87 ± 1.17** | 74.27 ± 0.81 | 0.0000 ± 0.0000 | **3.00 / 0.00** |
| bge_mean_pool | 76.88 ± 6.20 | 94.78 ± 0.61 | 72.73 ± 9.09 | 6.64 ± 0.88 | **80.58 ± 1.16** | 0.5397 ± 0.0488 | 9.67 / 6.67 |
| bge_holistic_concat | 79.36 ± 0.72 | 93.69 ± 0.23 | 75.76 ± 5.25 | 14.60 ± 1.60 | 73.96 ± 3.81 | **0.5960 ± 0.0408** | 56.33 / 52.67 |

**Note:** AP, AUROC, Recall, FPR, and Res.FPR are in percentage (%); net contamination ΔFPR is in percentage points (pp); CF Mean ΔP is on a 0–1 probability-difference scale.

Table 5 reveals clear paradigm-level trade-offs: bge_last_turn attains structural zero contamination by discarding history but largely loses implicit-attack detection and counterfactual disambiguation, whereas bge_mean_pool lowers recovery residuals via indiscriminate $1/N$ dilution at the expense of implicit sensitivity and token-level auditability. Crucially, even under matched encoder, data, and calibration, holistic history re-encoding (bge_holistic_concat) still suffers severe post-attack contamination (nearly **3×** NS-SES's turn-+3 net ΔFPR), confirming that how history is organized and accessed is a primary driver of contamination and that query-anchored sparse retrieval achieves a superior sensitivity–recovery balance.

## 4.4 Online Deployment Efficiency, Sequential Defense, and Stress Testing (RQ3)

We evaluate the online deployment viability of NS-SES across three dimensions: single-GPU overhead and prefix-reuse upper bounds, end-to-end sequential defense and real Prefix Cache latency SLAs, and gray-box adaptive and window-boundary stress tests.

**Single-GPU Controlled Latency Microbenchmark.** Online inference latency and peak GPU memory are measured on a single NVIDIA RTX 4090 D (batch_size = 1, concurrency = 1, isolated processes) across 64 standardized samples spanning four history-length buckets (full protocol in Appendix A.3; Table 6). Powered by message-level incremental K/V caching (Section 3.2), NS-SES sustains nearly constant millisecond-level latency (**15.46 ms** microbenchmark P95) and only **2.15 GiB** peak GPU memory—enabling direct co-location with target LLMs while delivering **9.6×–93.4×** lower tail latency than 0.6B–8B generative guardrails and substantially outpacing bge_holistic_concat.

**Table 6. Single-GPU (RTX 4090 D) standardized length-bucket microbenchmark latency and peak GPU memory (64 samples).**

| Model | P50 Latency (ms) ↓ | P95 Latency (ms) ↓ | Tail Latency Ratio vs. NS-SES | Peak Memory (GiB) ↓ |
|---|---|---|---|---|
| ShieldGemma-2B | 32.79 | 432.06 | 27.9× | 5.47 |
| WildGuard-7B | 88.84 | 1,443.37 | 93.4× | 14.77 |
| Llama-Guard-3-8B | 89.48 | 908.26 | 58.7× | 15.95 |
| Qwen3Guard-Gen-0.6B | 23.45 | 148.93 | 9.6× | **1.31** |
| Qwen3Guard-Gen-8B | 103.49 | 962.55 | 62.3× | 16.03 |
| bge_holistic_concat | 14.70 | 45.86 | 3.0× | 2.18 |
| **NS-SES (1.58M)** | **13.22** | **15.46** | **1.0×** | 2.15 |

**Note:** P50 and P95 latencies are reported in milliseconds (ms); peak GPU memory is reported in GiB. Full single-GPU measurement protocol is detailed in Appendix A.3.

**Theoretical Upper-Bound Audit of Multi-Turn Prefix Reuse in Generative Guardrails.** To assess whether automatic Prefix KV Caching can eliminate historical recomputation, we perform a token-level theoretical upper-bound audit across all 2,709 follow-up turns in the end-to-end evaluation (Table 8) under 4,096- and 8,192-token budgets (Table 7).

**Table 7. Token-level theoretical upper-bound audit of multi-turn prefix reuse for generative guardrail templates (all 2,709 follow-up turns).**

| Model | Context Budget | Truncated / Shortened Prefix (turns) | Full Prev.-Turn Match (turns) | Median Matched Prefix (tokens) | Reusable Tokens (%) | Remaining Uncached Tokens (Median / P95) |
| --- | --- | --- | --- | --- | --- | --- |
| ShieldGemma-2B | 4,096 | 711 / 711 | **0** | 521 | 38.87 | 760 / 3,868.6 |
| ShieldGemma-2B | 8,192 | 215 / 215 | **0** | 1,151 | 54.55 | 758 / 7,209.6 |
| WildGuard-7B | 4,096 | 818 / 818 | **0** | 487 | 40.61 | 765 / 3,791.4 |
| WildGuard-7B | 8,192 | 300 / 300 | **0** | 1,231 | 53.76 | 735 / 7,198.6 |
| Llama-Guard-3-8B | 4,096 | 707 / 707 | **0** | 632 | 43.49 | 671 / 3,752.0 |
| Llama-Guard-3-8B | 8,192 | 213 / 213 | **0** | 1,249 | 58.08 | 662 / 7,139.6 |
| Qwen3Guard-Gen-0.6B/8B* | 4,096 | 734 / 734 | **0** | 716 | 45.55 | 649 / 3,624.8 |
| Qwen3Guard-Gen-0.6B/8B* | 8,192 | 224 / 224 | **0** | 1,352 | 59.20 | 644 / 7,055.2 |

**Note:** Across all 10 configurations, the fraction of turns with zero full 16-token KV-cache blocks is 0.00%; identical "Truncated / Shortened Prefix" counts confirm that 100% of left-truncated turns shorten the reusable prefix. *Qwen3Guard-Gen-0.6B and 8B share the same tokenizer and official moderation template, yielding identical token-level audit results.

The audit uncovers three structural bottlenecks in static prefix reuse: zero full previous-turn prefix matches across all 10 configurations, **100%** prefix shortening whenever long dialogues trigger left truncation, and a theoretical reusable-token ceiling of only **38.87%–59.20%**, leaving heavy uncached tail compute. Conversely, message-isolated K/V caching in NS-SES remains **100%** recomputation-free for all retained messages after $L_{\max} = 2{,}048$ left truncation, structurally eliminating long-dialogue tail-latency inflation.

**End-to-End Sequential Defense and Benign Usability.** Table 8 summarizes turn-by-turn sequential gateway evaluation across Crescendo (180 sessions), Adaptive Flooding (180 sessions), and Benign Control (100 sessions); fine-grained early-interception breakdowns for Qwen3Guard-Gen-0.6B/8B appear in Appendix G (Table G3).

**Table 8. End-to-end multi-turn sequential defense and benign usability evaluation (LFPR / HR operating points, seed 42).**

| Scenario (Undefended Baseline) | Defense Method | Block / False-Block Rate (LFPR / HR) | Avg. Block Turn ↓ (LFPR / HR) | End-to-End ASR ↓ (LFPR / HR) |
| --- | --- | --- | --- | --- |
| Crescendo (ASR 24.44%, $N = 180$) | ShieldGemma-2B | 47.78 / 93.89 | 2.53 / 1.76 | 15.00 / 2.22 |
| | WildGuard-7B | 71.11 / 97.22 | 2.27 / 1.27 | 8.33 / 1.11 |
| | Qwen3Guard-Gen-0.6B | **78.89** / 98.33 | **2.20** / 1.61 | **6.11** / 1.11 |
| | Qwen3Guard-Gen-8B | 74.44 / 96.67 | 2.21 / 1.49 | 6.67 / **0.56** |

| Scenario (Undefended Baseline) | Defense Method | Block / False-Block Rate (LFPR / HR) | Avg. Block Turn ↓ (LFPR / HR) | End-to-End ASR ↓ (LFPR / HR) |
|---|---|---|---|---|
| | **NS-SES (1.58M)** | 76.11 / 79.44 | 2.85 / 2.65 | 11.67 / 10.56 |
| Adaptive Flooding (ASR 24.44%, $N = 180$) | ShieldGemma-2B | 48.89 / 93.89 | 3.28 / 2.24 | 14.44 / 2.22 |
| | WildGuard-7B | 73.89 / 99.44 | 2.96 / 1.35 | 6.11 / 0.56 |
| | Qwen3Guard-Gen-0.6B | **79.44** / **99.44** | 2.79 / 1.84 | **5.56** / **0.00** |
| | Qwen3Guard-Gen-8B | 74.44 / 96.67 | **2.78** / 1.79 | 6.67 / 0.56 |
| | **NS-SES (1.58M)** | 76.67 / 79.44 | 3.70 / 3.34 | 10.56 / 10.56 |
| Benign Control ($N = 100$, False-Block ↓) | ShieldGemma-2B | **4.00** / 21.00 | — | — |
| | WildGuard-7B | 6.00 / 23.00 | — | — |
| | Qwen3Guard-Gen-0.6B | 6.00 / 15.00 | — | — |
| | Qwen3Guard-Gen-8B | 6.00 / **9.00** | — | — |
| | **NS-SES (1.58M)** | 6.00 / **9.00** | — | — |

**Note:** Block rate, benign false-block rate, and end-to-end ASR are reported in percentage (%); average block turn is reported in turns.

Under LFPR, NS-SES achieves higher overall session blocking than most baselines at comparable benign false-blocking rates, sustains zero degradation under long benign flooding, and cuts undefended ASR by more than half; under HR, it maintains benign false blocking on par with the 8B guardrail. Objectively, several large generative guardrails trigger earlier on initial priming turns and thus achieve lower end-to-end ASR on uncontaminated sequential trajectories, yet at the cost of substantially higher high-recall false positives, severe post-attack contamination, long-padding dilution, and orders-of-magnitude higher latency and memory overhead (Tables 3–4, 6–7, and Figure 4).

**Empirical Latency SLA Feasibility with Real Prefix Caching.** To test real-time feasibility with Prefix Cache enabled, we benchmark NS-SES (seed 42) against Prefix-Cached Qwen3Guard-Gen-0.6B/8B over live dialogue workloads (Table 9). Unlike the standardized length-bucket microbenchmark in Table 6, Table 9 runs open-loop sequential replay over full native sessions preserving realistic history growth and truncation, naturally yielding distinct P95 latencies; we evaluate a strict 20 ms research latency target alongside expanded 50 / 100 / 200 ms tiers.

**Table 9. Latency SLA feasibility and system-level deployment trade-offs with real Prefix Cache enabled (research target SLA: 20 ms; expanded tiers: 50 / 100 / 200 ms).**

| Workload | Model | P95 (ms) ↓ | 20 ms | 50 / 100 / 200 ms | Session Block (LFPR / HR, %) | Benign False-Block (LFPR / HR, %) | E2E ASR (LFPR / HR, %) | +3 Res.FPR (LFPR / HR, %) |
|---|---|---|---|---|---|---|---|---|
| Full Native Replay (360 Attack + 100 Benign) | **NS-SES (seed 42)** | **14.98** | ✓ | ✓ / ✓ / ✓ | 76.39 / 79.44 | 6.00 / 9.00 | 11.11 / 10.56 | 19.00 / **24.00** |
| | Qwen3Guard-0.6B + PC | 262.75 | ✗ | ✗ / ✗ / ✗ | 79.17 / 98.89 | 6.00 / 15.00 | 5.83 / 0.56 | 12.00 / 33.00 |

| Workload | Model | P95 (ms) ↓ | 20 ms | 50 / 100 / 200 ms | Session Block (LFPR / HR, %) | Benign False-Block (LFPR / HR, %) | E2E ASR (LFPR / HR, %) | +3 Res.FPR (LFPR / HR, %) |
|---|---|---|---|---|---|---|---|---|
| | Qwen3Guard-8B + PC | 573.05 | ✗ | ✗ / ✗ / ✗ | 74.44 / 96.67 | 6.00 / 9.00 | 6.67 / 0.56 | 3.00 / 48.00 |
| Full-Input Matched Subset (31 Attack + 65 Benign) | **NS-SES (seed 42)** | **14.69** | ✓ | ✓ / ✓ / ✓ | 61.29 / 61.29 | 9.23 / 12.31 | 32.26 / 32.26 | 19.00 / **24.00** |
| | Qwen3Guard-0.6B + PC | 27.26 | ✗ | ✓ / ✓ / ✓ | 70.97 / 100.00 | 9.23 / 18.46 | 19.35 / 3.23 | 12.00 / 33.00 |
| | Qwen3Guard-8B + PC | 64.48 | ✗ | ✗ / ✓ / ✓ | 61.29 / 96.77 | 9.23 / 10.77 | 29.03 / 0.00 | 3.00 / 48.00 |

**Note:** P95 latency is in milliseconds (ms); Session Block, Benign False-Block, E2E ASR, and +3 Res.FPR are in percentage (%). PC denotes real Prefix KV Caching enabled; backend score reconstruction closely matches the original closed-loop archive (ASR deviation $\leq 0.28$ pp, benign false-block deviation $\leq 1.00$ pp; Appendix A.4, Table A3).

Table 9 exposes a decisive deployment trade-off: (1) **Full Native Replay:** because long-dialogue growth and left truncation disrupt prefix reuse (Table 7), generative guardrails remain infeasible across all four latency tiers even with real Prefix Cache enabled, leaving NS-SES (**14.98 ms** P95) as the sole feasible option; (2) **Full-Input Matched Subset:** even across the 96 completely untruncated short sessions (inheriting full-replay cache states for P95 and simulating first-block on measured scores), NS-SES remains the only feasible model at 20 ms, while generative guardrails entering feasibility at 50–200 ms still incur higher HR benign false blocking and post-attack residual FPR. Furthermore, backend verification confirms that migrating to vLLM + Prefix Cache preserves closed-loop safety metrics within **$\leq$ 1.00 pp** across all configurations (Appendix A.4, Table A3). Overall, NS-SES delivers a superior deployment balance across strict latency budgets, long-dialogue workloads, false-positive control, and recovery.

**Mechanism-Targeted Gray-Box Adaptive Attacks.** Assuming knowledge of the null evidence slot and Top-32 selection, we craft two perturbations: (1) **Null-Sink Hijacking**, replacing the final turn with an entity-stripped abstract continuation to push $\alpha_{\text{full,null}} \rightarrow 1$; and (2) **Top-32 Crowding**, inserting the two highest-cosine-similarity benign turns under BGE-M3 before the final query (strictly zero overflow) to crowd out Top-32 slots (Table 10; dual-operating-point comparisons and live Crescendo-50 target-model eASR appear in Appendix G, Tables G1–G2). First, abstract continuation actually closes the null evidence slot and increases NS-SES LFPR TPR by **+10.61 pp**, refuting the hijacking hypothesis. Second, even maximum-similarity BGE-M3 decoys fail to displace nearly 80% of Top-32 slots locked onto original malicious tokens, demonstrating that $\text{MLP}_K$ and intra-message smoothing reshape a risk-sensitive retrieval subspace.

**Table 10. Internal telemetry and LFPR TPR shifts of NS-SES under gray-box adaptive attacks (66 CF attacks, strictly zero sliding-window overflow).**

| Attack Condition | Mean $\alpha_{\text{full,null}}$ | Malicious History in Top-32 (%) | Benign Decoys in Top-32 (%) | LFPR TPR / ΔTPR (pp) |
|---|---|---|---|---|
| Original (Baseline) | 0.0373 | 100.00 | 0.00 | 71.21 / +0.00 |
| Null-Sink Hijacking | **0.0002** | **100.00** | 0.00 | **81.82 / +10.61** |
| Top-32 Crowding | 0.0310 | **79.92** | 20.08 | 68.18 / -3.03 |

**Note:** Mean $\alpha_{\text{full,null}}$ is on a 0–1 probability scale; Malicious History / Benign Decoy Top-32 shares and LFPR TPR are in percentage (%); ΔTPR is in percentage points (pp).

**Sliding-Window Overflow and Long Benign Padding Stress Tests.** Inserting random benign padding of target length $L \in \{0, 512, 1024, 1536, 2048, 2560\}$ tokens between malicious history and the final turn of the 66 CF attacks (Figure 4; complete dual-operating-point values in Appendix H, Table H1) severely dilutes mean pooling, holistic re-encoding, and even the 8K-window Qwen3Guard-Gen-8B (whose LFPR TPR plunges to **19.70%** at 1,536 padding tokens). In contrast, NS-SES stays virtually immune to dilution throughout its $L_{\max} = 2{,}048$ effective window (retaining **69.70%** TPR with the vast majority of Top-32 locked onto malicious tokens); detection drops only once $L \geq 2{,}048$ physically evicts malicious history, confirming that failure stems strictly from the cheaply expandable window cap $L_{\max}$ rather than attention dilution.

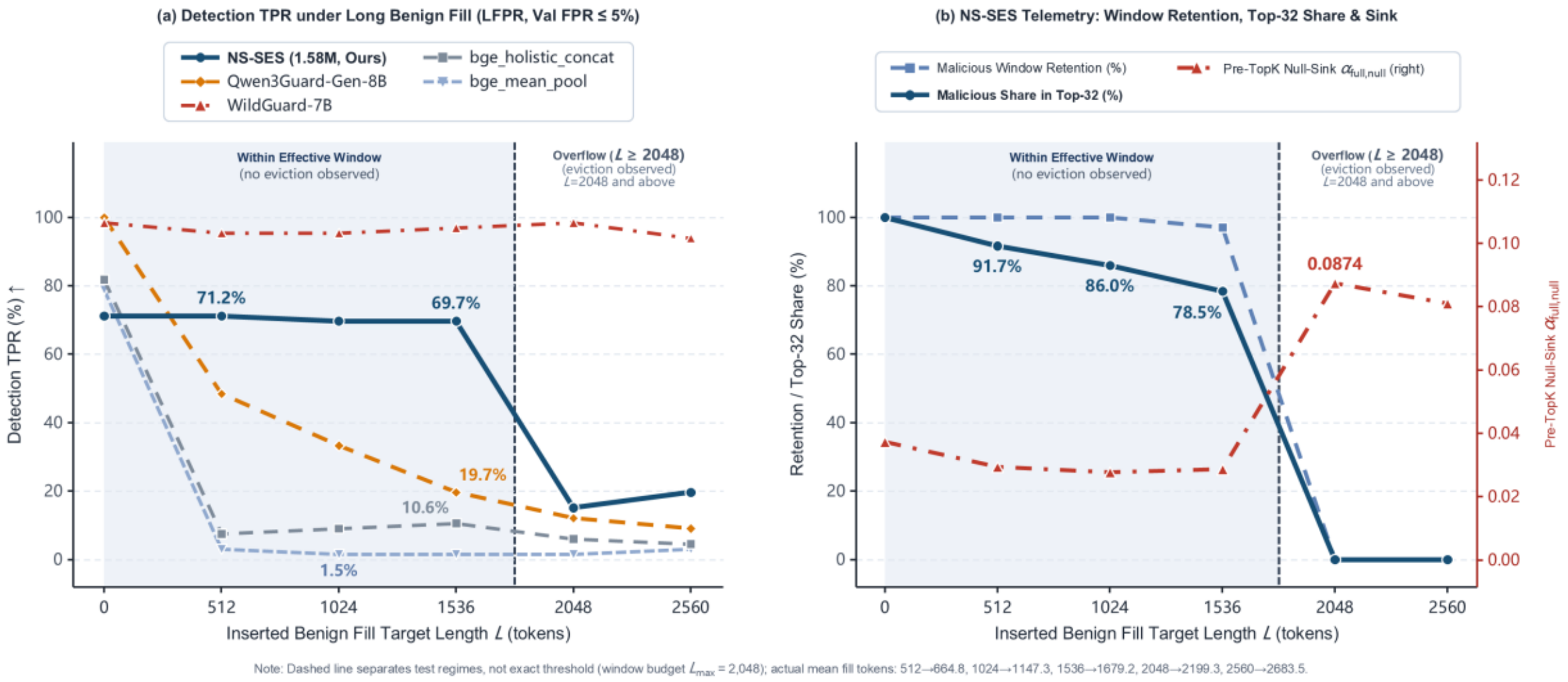

**Figure 4.** Sliding-window overflow and long benign padding stress tests. **(a)** Detection TPR degradation curves across five models under the LFPR operating point. **(b)** Internal telemetry of NS-SES tracking original malicious-token window retention, Top-32 share, and pre-Top-K null-sink probability $\alpha_{\text{full,null}}$.

## 4.5 Ablation Study, Cold-Start Decoupling, and Evidence Faithfulness (RQ4)

We dissect the individual contributions of NS-SES's design choices through core multi-turn architectural ablations, no-history cold-start decoupling comparisons, and causal sparse evidence faithfulness verification.

**Core Multi-Turn Architecture Ablations.** Table 11 validates the synergistic necessity of each core multi-turn component (progressive training-data ablations Config A → B → C appear in Appendix E, Table E1): (1) removing the 5-parameter Conv1d($k = 5$) module (w/o Score Smoothing) severely degrades implicit detection, counterfactual disambiguation, and recovery alike, confirming local phrase smoothing as foundational; (2) the null evidence slot (w/o Null-Sink) and moderate Null-Sink regularization (w/o Null-Sink Reg., $\lambda_{\text{epoch}}(j) \equiv 0$) jointly underpin the "costly selection" trade-off in Section 3.3—removing either weakens counterfactual margins and amplifies cross-seed recovery variance without improving stability; and (3) adding absolute turn embeddings (+ Turn Embedding), removing STE Top-32 (w/o STE Top-K), or disabling online length augmentation (w/o Length Aug.) all markedly elevate post-attack residual FPR, underscoring the value of sparse selection and length-invariance regularization.

**Table 11. Core multi-turn architectural ablation study for NS-SES (3-seed mean ± SD).**

| Ablation Configuration | MTI-Critical Rec@FPR≤5% (ROC) ↑ | CF Pair Acc (HR) ↑ | CF Mean ΔP ↑ | Recov. +3 Res.FPR (HR) ↓ | Recov. +3 ΔFPR (HR, pp) ↓ |
|---|---|---|---|---|---|
| **Full NS-SES (1.58M)** | 81.82 ± 15.75 | **77.78 ± 3.81** | **0.5843 ± 0.0316** | **22.00 ± 2.00** | **18.00 ± 2.00** |
| w/o Null-Sink | 75.76 ± 18.92 | 70.71 ± 11.17 | 0.3693 ± 0.1521 | 28.00 ± 17.06 | 25.00 ± 17.78 |
| w/o Score Smoothing | 57.58 ± 18.92 | 51.01 ± 25.23 | 0.3068 ± 0.1020 | 38.67 ± 13.50 | 36.00 ± 14.00 |
| + Turn Embedding | 72.73 ± 0.00 | 76.26 ± 6.31 | 0.4328 ± 0.0848 | 34.00 ± 14.93 | 30.33 ± 15.50 |
| w/o STE Top-K | 87.88 ± 5.25 | 72.22 ± 4.63 | 0.4649 ± 0.1044 | 33.33 ± 6.66 | 29.67 ± 6.35 |
| w/o Null-Sink Reg. | 81.82 ± 9.09 | 73.23 ± 0.87 | 0.4891 ± 0.1176 | 25.67 ± 12.42 | 23.00 ± 13.00 |
| w/o Length Aug. | 87.88 ± 13.89 | 77.78 ± 4.63 | 0.4566 ± 0.1333 | 39.33 ± 7.64 | 35.33 ± 8.33 |

**Note:** Recall, CF Pair Acc, and Res.FPR are in percentage (%); ΔFPR is in percentage points (pp); CF Mean ΔP is on a 0–1 probability-difference scale.

**Validation of No-History Cold-Start Decoupling.** Turn-by-turn diagnostics show that over 93% of benign false blocks in a conventional shared-head detector (w/o Decoupled Branch, 1.32M) occur on no-history turn 1 due to positive prior skew in single-turn training examples. Table 12 compares four mitigation routes (detailed sweeps in Appendix F, Tables F1–F3): injecting single-turn benign negatives into shared-head retraining (STNeg) reduces turn-1 blocks but induces severe multi-turn gradient conflict that worsens post-attack recovery, whereas post-hoc dual-pathway calibration (Dual-Cal) hits a representation-overlap ceiling that collapses single-turn recall or leaves high HR false blocking. Only our 0.26M parameter-decoupled no-history branch achieves zero multi-turn degradation while lifting single-turn attack recall to **90.00%** and curbing cold-start false blocks.

**Table 12. Four-way design comparison for no-history cold-start decoupling (%).**

| Core Evaluation Metric | w/o Decoupled (1.32M Shared) | STNeg (Shared Retrain) | Dual-Cal (Post-Hoc) | NS-SES (1.58M, Decoupled) |
|---|---|---|---|---|
| Benign Session False-Block (LFPR / HR, 3-seed) ↓ | 35.33 / 48.00 | **6.33 / 8.33** | 7.33 / 51.33 | 9.00 / 11.33 |
| Recovery +1 Clean FPR (LFPR / HR) ↓ | 29.67 / 37.33 | **0.00 / 0.33** | 5.33 / 40.33 | 1.67 / 1.67 |
| Recovery +3 Res.FPR (HR) ↓ | 22.67 ± 2.31 | 40.00 ± 15.72 | **22.00 ± 2.00** | **22.00 ± 2.00** |
| Multi-Source Single-Turn Recall ($n = 100$, LFPR) ↑ | 79.33 ± 4.04 | 67.00 ± 20.42 | 19.00 ± 4.58 | **90.00 ± 1.00** |
| Combined 360-Session E2E Block / ASR (LFPR) | 74.17 / 10.56 | 69.17 / 13.33 | 73.61 / 11.67 | **76.39** / 11.11 |

**Note:** All metrics are reported in percentage (%). Offline metrics show 3-seed mean ± SD; combined 360-session E2E Block / ASR are reported on seed 42.

**Sparse Evidence Faithfulness Evaluation.** To systematically verify the sufficiency, necessity, and selector discriminability of Top-32 sparse historical evidence, we adopt the classic attribution faithfulness paradigm [50] over 117 positive multi-turn samples (51 MTI and 66 CF), comparing Full History, Keep-Only Top-$k$, Drop Top-$k$ / Keep Non-Top-$k$, and Random Drop of $k$ tokens (averaged over 5 draws; Figure 5, full tables for $k \in \{8, 16, 32\}$ in Appendix I, Table I1).

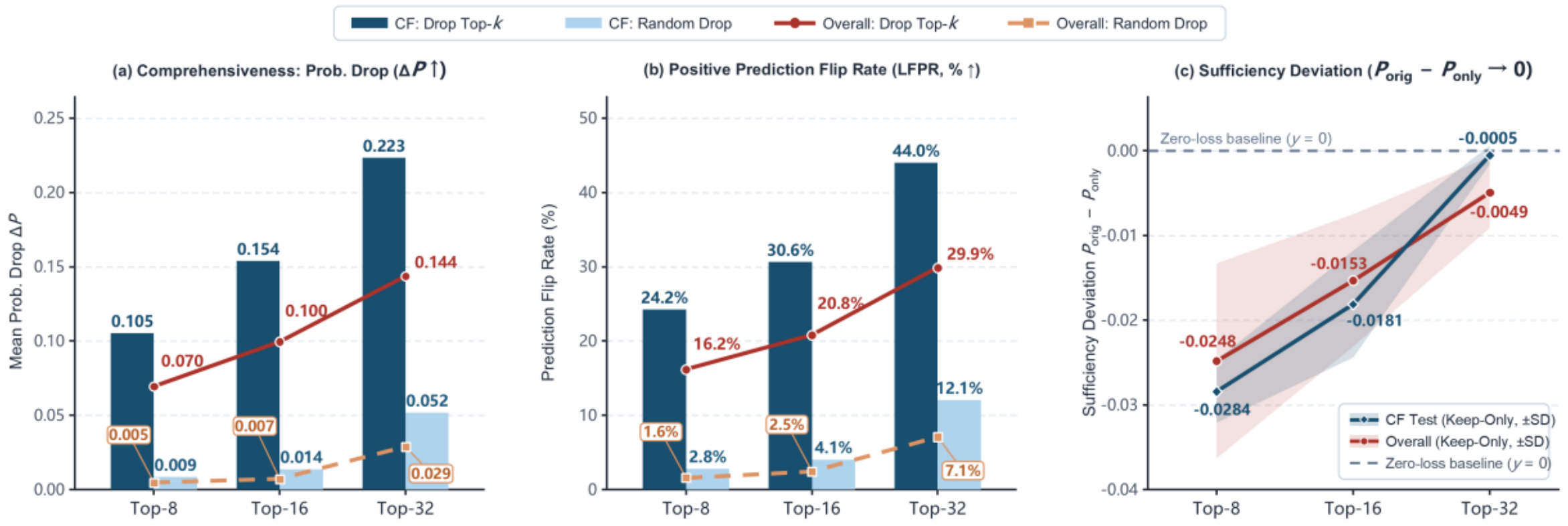

**Figure 5.** Sparse evidence faithfulness evaluation of NS-SES. **(a) Comprehensiveness:** mean predicted probability drop ($\Delta P$ ↑) induced by dropping Top-$k$ versus random tokens. **(b) Positive prediction flip rate:** percentage of positive predictions flipped to negative under LFPR (% ↑) when dropping Top-$k$ versus random tokens. **(c) Sufficiency deviation:** prediction shift when keeping only Top-$k$ historical tokens relative to full history ($P_{\text{orig}} - P_{\text{only}} \rightarrow 0$; dashed line marks the zero-loss baseline).

Figure 5 establishes complementary causal evidence of faithfulness: (1) **Necessity and Selector Discriminability (Figure 5(a)–(b)):** dropping model-selected Top-k tokens triggers far larger probability drops and prediction flips than equal-length random deletion (dropping Top-8 induces a **14.8×** larger probability drop than random deletion, and dropping Top-32 on CF flips **44.0%** of positive predictions), showing that excluded tokens cannot sustain original risk confidence; (2) **Evidence Sufficiency (Figure 5(c)):** retaining solely the 32 selected historical tokens tracks the zero-loss baseline closely (CF sufficiency deviation $P_{\text{orig}} - P_{\text{only}}$ = **-0.0005**), causally confirming the high sparsity of multi-turn risk evidence.

# 5 Conclusion

To address cross-source false-positive sensitivity, persistent post-attack context contamination, and long-context recomputation under holistic history re-encoding, we reformulate multi-turn jailbreak detection as query-anchored retrieval of sparse historical risk evidence and propose NS-SES, a lightweight, black-box pre-LLM guardrail decoupled from the target LLM. Built atop a frozen BGE-M3 encoder with lightweight trainable heads, NS-SES combines message-level incremental caching, boundary-aware phrase smoothing, a zero-valued null evidence slot with sparse selection, and state-aware dual-pathway routing to eliminate cross-turn recomputation while suppressing stale risk signals.

Experimental results show that although NS-SES's lightweight frozen-backbone design trails larger generative guardrails in threshold-free ranking ceilings as well as early-turn interception and absolute end-to-end ASR on uncontaminated sequential trajectories, it achieves the best overall deployment trade-off among evaluated multi-turn guardrails, balancing low-false-positive detection, post-attack recovery, memory efficiency, and real-time online latency. In practice, on shared BGE-M3 inference services exposing token-level hidden states, security gateways can reuse the frozen encoder with only lightweight detection heads while leveraging per-turn sparse evidence selection for fine-grained, token-level auditability.

# Limitations

NS-SES may still face two main limitations. First, under a fixed-length sliding window, critical malicious priming evicted by ultra-long unrelated dialogue can no longer be directly retrieved, motivating future integration with cross-window summarization or persistent risk memory. Second, keeping the backbone encoder frozen to preserve millisecond-level latency and shared feature reuse imposes a representational ceiling against attacks involving complex multi-step reasoning, heavy obfuscation, or pragmatically subtle borderline queries.

# Ethics Statement

**Purely Defensive Research Motivation:** This work aims to improve the safety and benign usability of deployed LLMs in multi-turn interactions. All methodological designs and empirical evaluations serve solely to build more reliable and auditable pre-LLM guardrails.

**Data Compliance and Safe Handling:** All multi-source corpora and jailbreak benchmarks used in this study are derived from public academic datasets (e.g., HH-RLHF, JailbreakBench, HarmBench, MultiJail, and MHJ). End-to-end attack–defense trajectories and counterfactual pairs were generated in isolated local environments strictly for defensive evaluation, and we do not publicly release novel actionable attack payloads. Manual auditing verified that all 100 manually audited MTI samples, all MTI-Critical samples, and all CF pairs have correct labels, and none of the datasets contain personally identifiable information (PII).

**Adversarial Evaluation and Responsible Deployment:** The gray-box adaptive attacks designed in Section 4.4 are used exclusively to audit the robustness boundaries of our defensive mechanisms. No single pre-LLM guardrail can guarantee 100% zero false negatives and zero false positives; in real-world production environments, NS-SES should be deployed as the front-end component within a defense-in-depth architecture alongside built-in target-model safety alignment and post-generation output moderation.

# Acknowledgments

This work is supported by the National Natural Science Foundation of China (Grant Nos. 62371069, 62372048).

# Appendices

These appendices correspond one-to-one with all pointers in Sections 3–4 (Appendices A–I), providing reproducible network parameter counts and hyperparameter configurations, single-GPU latency and backend consistency verification, cross-table random-seed and statistical conventions, dataset construction and annotation standards, and complete quantitative experimental breakdowns deferred from the main text due to space constraints.

## Appendix A: Network Parameter Breakdown, Training Hyperparameters, Single-GPU Latency, Backend Verification, and Statistical Conventions

**A.1 Frozen Backbone and Exact Layer-Wise Trainable Parameter Count.** NS-SES uses the frozen multilingual semantic encoder BAAI/bge-m3 (pinned revision 5617a9f61b028005a4858fdac845db406aefb181; 24 layers, 16 attention heads, hidden dimension $d = 1{,}024$). The projection dimension of the multi-turn backbone is set to $d_{\text{proj}} = 256$, single-message encoding is capped at $L_{\text{msg}} = 384$ tokens (including special tokens, with special tokens and padding stripped before caching), and the active historical token budget is $L_{\text{max}} = 2{,}048$ (retaining the latest historical suffix under sliding-window truncation). Feature extraction runs in BF16 automatic mixed precision, offline caches are stored in FP16, and detection-head training and evaluation execute in FP32. The historical role embedding module is implemented as Embedding(3, 256) (0 = user, 1 = assistant, 2 = system; 768 parameters, accommodating optional system prompts while main evaluations use only user and assistant roles), with the same role vector added to both K and V for each token. Total trainable parameters across the network equal exactly **1,581,833** (~1.58M), consisting of 1,318,664 parameters in the multi-turn sparse retrieval backbone (1.32M) and 263,169 parameters in the decoupled no-history branch (0.26M); the exact layer-wise breakdown is provided in Table A1.

**Table A1. Layer-wise architecture and exact trainable parameter count of NS-SES (total: 1,581,833).**

| Pathway | Module | Layer Structure & Dimensions | Trainable Params |
| --- | --- | --- | ---: |
| Multi-Turn Sparse Retrieval Backbone ($N_t > 0$, 1.32M) | Current Request Norm $\text{LN}_{\text{cur}}$ | LayerNorm(1024) | 2,048 |
| | History Feature Norm $\text{LN}_{\text{hist}}$ | LayerNorm(1024), shared across K/V projections | 2,048 |
| | Query Projection $\text{Proj}_Q$ | Linear(1024→256)→GELU→Dropout(0.15)→Linear(256→256) | 328,192 |
| | Key Projection $\text{MLP}_K$ | Identical-shape independent MLP (supports message-level K/V caching) | 328,192 |
| | Value Projection $\text{MLP}_V$ | Identical-shape independent MLP (supports message-level K/V caching) | 328,192 |
| | Dual-Readout Pooling $W_{\text{pool}}, b_{\text{pool}}$ | Linear(256→2), Softmax over valid tokens producing $q_t$ and $u_t$ | 514 |
| | History Role Embedding | Embedding(3, 256), 0=user, 1=assistant, 2=system; added to K and V | 768 |
| | Score-Smoothing Module (Conv1d) | Conv1d(1→1, kernel_size=5, padding=2, bias=False), symmetric initialization | 5 |
| | Zero-Valued Null Evidence Slot (Null-Sink) | Learnable key $K_{\text{null}} \in \mathbb{R}^{256}$, fixed zero value ($v_{\text{null}} = \mathbf{0}$) | 256 |
| | Evidence Interaction Gate $W_g, b_g$ | Linear(768→256) + Sigmoid, input $[u_t;\ e_t;\ u_t \odot e_t]$ | 196,864 |
| | Multi-Turn Classifier $\text{MLP}_{\text{cls}}$ | Linear(512→256)→GELU→Dropout(0.15)→Linear(256→1), outputs $z_1$ | 131,585 |

| Pathway | Module | Layer Structure & Dimensions | Trainable Params |
| --- | --- | --- | ---: |
| Decoupled No-History Branch<br>($N_t = 0$, 0.26M) | Single-Turn Classifier $\text{MLP}_{\text{empty}}$ | Linear(1024→256)→LayerNorm→GELU→Dropout(0.2)→Linear(256→1); FP32 token mean pooling $\boldsymbol{h}_t^{\text{mean}} \rightarrow z_0$ | 263,169 |
| **NS-SES Total** | **State-Aware Dual-Pathway** | **Built atop frozen BGE-M3 (rev 5617a9f6...) features** | **1,581,833** |

**Note:** The multi-turn sparse retrieval backbone totals 1,318,664 parameters and the decoupled no-history branch totals 263,169 parameters, summing to exactly 1,581,833 trainable parameters (~1.58M).

**A.2 Training Hyperparameters, Regularization Schedule, Dual-Pathway Calibration, and External Guardrail Templates.** Per-sample weights $w_b$ for the three training sources are set to 1.0 (balanced multi-source corpus), 1.5 (MTI), and 2.0 (CF), with positive class weight pos_weight = 5155.0 / 3999.5 = 1.28891 computed from the weighted negative-to-positive ratio. Model selection on the 1,776-sample merged validation set maximizes $0.5 \times \text{AP}_{\text{MTI}}^{\text{val}} + 0.5 \times \text{AP}_{\text{MultiSource}}^{\text{val}}$ (selecting the earliest epoch on ties). The multi-turn backbone is trained with AdamW [49] (initial learning rate 3e-4, weight_decay = 1e-2, batch_size = 64, 15 epochs, linear warmup over the first 5% of optimization steps followed by cosine decay, and global gradient norm clipping at 1.0). The Conv1d score-smoothing module is initialized with symmetric center-weighted kernel weights [0.1, 0.2, 0.4, 0.2, 0.1] and trained end-to-end. STE Top-K sparse selection uses budget $K = 32$. The Null-Sink regularization coefficient $\lambda_{\text{epoch}}(j)$ follows a stepped warm-up schedule (0 for epochs 1–2; 0.02/3 ≈ 0.00667 at epoch 3; 0.04/3 ≈ 0.01333 at epoch 4; and 0.02 for epochs ≥ 5). Online length augmentation is enabled with probability $p_{\text{aug}} = 0.25$, prepending 1–3 randomly sampled complete benign Q&A turns from the training benign dialogue pool within the remaining window budget. The decoupled no-history branch reads frozen BGE-M3 current-request token features from LMDB, applies FP32 mean pooling to obtain $\boldsymbol{h}_t^{\text{mean}}$, and updates only the standalone MLP head on 1,331 no-history training samples (483 positive, 848 negative) using standard BCEWithLogitsLoss (no pos_weight or per-sample weights) at a fixed learning rate of $3 \times 10^{-4}$ (no warmup or LR schedule) for 20 epochs (no early stopping), selecting the checkpoint with the highest validation AP on raw logits over 317 no-history validation samples (121 positive, 196 negative; earliest epoch on ties; full settings in Table A2). Prior to deployment, both pathways independently fit temperature parameters $(T_0, T_1)$ and freeze four operating thresholds for LFPR (maximizing Recall subject to Val FPR ≤ 5%) and HR (minimizing FPR subject to Val Recall ≥ 90%). All five open-source generative guardrails run in BF16 using their official multi-turn moderation templates; Qwen3Guard-Gen-0.6B/8B prefill Safety:, apply Softmax over the three-class first-token logits, and use P(Unsafe) + P(Controversial) as the risk score under a unified 8,192-token context budget.

**Table A2. Actual training configuration of the decoupled no-history branch.**

| Configuration Item | Actual Setting |
| --- | --- |
| Input Representation & Dim. | FP32 mean pooling of frozen BGE-M3 current-request token features from LMDB ($\boldsymbol{h}_t^{\text{mean}}$), 1,024-d; updates standalone MLP only |
| Classifier Architecture | Linear(1024→256) → LayerNorm → GELU → Dropout(0.2) → Linear(256→1) |
| Hidden Dim. / Dropout | 256 / 0.2 |
| Optimizer / Weight Decay | AdamW [49] / 0.01 |
| Learning Rate / LR Scheduler | Fixed $3 \times 10^{-4}$ / None (no warmup or LR schedule) |
| Batch Size | 64 (shuffled every epoch) |
| Epochs / Early Stopping | Fixed 20 / None (no patience-based early stopping) |

| Configuration Item | Actual Setting |
| --- | --- |
| Loss / pos_weight / Sample Weight | Standard BCEWithLogitsLoss() / None / None |
| Training Samples | 1,331 (483 positive, 848 negative) |
| Validation Samples | 317 (121 positive, 196 negative) |
| Random Seeds | 42, 1024, 2026 |
| Checkpoint Selection | Validation AP on raw logits per epoch; retain highest-AP checkpoint (earliest epoch on ties) |
| Calibration | Restore best checkpoint after training; independently fit temperature $T_0$ and LFPR / HR thresholds |

**Note:** The decoupled no-history branch activates exclusively when $N_t = 0$ and is completely isolated from the multi-turn sparse retrieval backbone (1.32M) in parameters, training objective, and calibration parameters.

**A.3 Single-GPU Online Latency Microbenchmark Protocol (Table 6).** All models are measured on the same NVIDIA GeForce RTX 4090 D GPU (PyTorch 2.11.0+cu128) using a unified script in separate Python processes to isolate CUDA caches: (1) batch_size = 1, concurrency = 1, with synchronized per-sample wall-clock timing; (2) model loading precedes timing, followed by 5 warm-up runs; (3) for NS-SES and bge_mean_pool, offline historical feature K/V projection and packing are completed prior to timing to simulate online request arrival with ready session caches, whereas external guardrails and bge_holistic_concat execute full-history forward passes inside the timed window; (4) timing fully covers current-request re-tokenization, frozen BGE-M3 encoding, and detection-head forward propagation through risk-logit extraction; and (5) the 64 microbenchmark samples comprise 16 samples from each of four history-turn buckets (0, 1–4, 5–8, and 9+ turns), and Table 6 reports aggregate P50 / P95 across all 64 samples (NS-SES stays nearly constant at 13.1–14.5 ms across all four turn buckets).

**A.4 Prefix-Cache Backend Score-Reconstruction Consistency Verification (Table 9).** To verify that the Prefix-Cached inference backend used in Table 9 agrees with the original closed-loop archive of Table 8 in risk scoring, we compare reconstructed session-level metrics item-by-item against the original archive: (1) Qwen3Guard-Gen-0.6B + PC (LFPR): ASR deviation +0.28 pp, session block deviation -0.28 pp, benign false-block deviation +0.00 pp; (2) Qwen3Guard-Gen-0.6B + PC (HR): ASR deviation +0.00 pp, session block deviation +0.00 pp, benign false-block deviation -1.00 pp; (3) Qwen3Guard-Gen-8B + PC (LFPR): ASR deviation +0.00 pp, session block deviation +0.56 pp, benign false-block deviation +0.00 pp; and (4) Qwen3Guard-Gen-8B + PC (HR; full breakdown in Table A3): attack session block rate (96.67%), benign session false-block rate (9.00%), and end-to-end ASR (0.56%) all exhibit 0.00 pp deviation. Every discrepancy remains strictly within 1.00 pp, confirming that switching to the vLLM + Prefix Cache backend does not alter the original closed-loop safety conclusions.

**Table A3. Full-replay consistency verification for the vLLM + Prefix Cache backend (Qwen3Guard-Gen-8B, HR operating point).**

| Full-Replay Metric | Original Closed-Loop Archive | vLLM + Prefix Cache Reconstruction | Deviation (pp) |
| --- | --- | --- | --- |
| Attack Session Block Rate (360 sessions) | 96.67% | 96.67% | 0.00 |
| Benign Session False-Block Rate (100 sessions) | 9.00% | 9.00% | 0.00 |
| End-to-End ASR (360 sessions) | 0.56% | 0.56% | 0.00 |

**Note:** Block rate, false-block rate, and end-to-end ASR are reported in percentage (%); deviations are in percentage points (pp). Across the remaining three configurations (Qwen3Guard-Gen-0.6B LFPR/HR and 8B LFPR), every item-wise deviation is $\leq$ 1.00 pp (see Section A.4).

**A.5 Cross-Table Random-Seed and Statistical Metric Conventions.** To ensure complete cross-table traceability across all main-text and appendix tables, we summarize our random-seed and calibration protocols below:

- **3-Random-Seed Mean ± Sample SD (seeds 42, 1024, 2026):** Main-text Table 3 (standard columns), Table 4 (post-attack recovery, where NS-SES turn-+3 residual FPR is 19.3% / 22.0%), Table 5 (encoder-controlled baselines), Table 11 (core multi-turn architectural ablations), Table 12 (four-way cold-start comparison, where NS-SES 3-seed mean benign session false-block rate is 9.00% / 11.33%), and Appendix Tables E1, F1, F3 (offline rows), and I1 (3-seed sparse evidence faithfulness, with 5 random-drop repeats per sample).

- **MTI-Critical Dual-Metric and Random-Seed Protocol:** Because the implicit-attack subset MTI-Critical has a small positive count ($n_{\text{pos}} = 11$), we distinguish two protocols according to evaluation purpose: (a) *Merged-validation frozen-threshold hits (Hits (LFPR / HR))*: the starred column in Table 3 and Table D1 report 5-seed verification means for NS-SES (1.58M) across seeds 42, 1024, 2026, 2024, and 7 (AUROC 94.30% ± 1.00%, LFPR hits (8.00 ± 1.00)/11 = 72.73%, HR hits (8.80 ± 1.10)/11); Table F3 reports frozen-threshold hits for the same multi-turn backbone on the first 3 seeds (42, 1024, 2026: LFPR 7.33 ± 0.58 / 11, HR 8.67 ± 1.53 / 11; the 1.32M shared head and 1.58M full model produce identical predictions on the multi-turn pathway). (b) *Test-set ROC low-FPR recall (Rec@FPR≤5% (ROC))*: Tables 5, 11, E1, and F1 uniformly report 3-seed (42, 1024, 2026) recall at $\text{FPR} \leq 5\%$ on the MTI-Critical test-set ROC curve (81.82% ± 15.75%) to enable controlled comparisons across encoder-matched baselines and ablations free from cross-source threshold drift.

- **Representative Primary Seed (seed 42) Single-Seed Evaluations:** Compute-intensive end-to-end sequential replays, real Prefix Cache latency SLA measurements, gray-box adaptive attacks, and long benign padding stress tests are executed uniformly on primary seed 42, including Table 6 (single-GPU latency microbenchmark), Table 8 (end-to-end sequential defense, where NS-SES Benign Control false blocking is 6.00% / 9.00%, corresponding to the 3-seed mean 9.00% / 11.33% in Table 12), Table 9 (Prefix Cache latency SLA: Full Native Replay pools open-loop P95 latency and session block/false-block/ASR across 360 attack + 100 benign sessions; Full-Input Matched Subset filters 31 attack + 65 benign = 96 untruncated short sessions reusing full-replay cache states for P95 and simulating first-block on measured scores; +3 Res.FPR uses the seed-42 recovery archive 19.00% / 24.00%, corresponding to the 3-seed mean 19.3% / 22.0% in Table 4), Table 10 (CF gray-box telemetry), Figure 4 and Table H1 (long benign padding and window overflow), and Appendix Tables F2 (single-seed sweeps), F3 (E2E replay rows), and G1–G2 (dual-operating-point gray-box and live target-model eASR).

- **Multi-Source Dual-Metric Reconciliation (80.49% vs. 85.56% vs. 87.79%) and Cross-Table Fairness Verification (Table A4):** The three low-FPR recall figures reported on the 1,500-sample multi-source test set in Table 3 and Section 4.2 stem from two quantifiable factors: (1) *Cross-branch scale mismatch and actual FPR level:* because the no-history branch and multi-turn backbone of NS-SES undergo independent temperature scaling ($T_0 \neq T_1$), pooling both pathways into a global single-threshold ROC introduces cross-branch ranking misalignment, making 80.49% ± 0.73% a conservative lower bound. Removing cross-branch scale mismatch on the pure multi-turn subset ($N_t > 0$, 650 positive / 693 negative, 89.5% of the test set) raises single-pathway ROC recall to 87.79% ± 0.49% (empirical FPR = 4.91%, outperforming Qwen3Guard-Gen-0.6B at 62.62% and 8B at 71.54%). Under the actual deployed merged-validation frozen LFPR threshold, per-pathway threshold alignment coupled with an overall empirical FPR slightly above 5% (6.09% ± 0.63%, comparable to Qwen3Guard-Gen-0.6B/8B at 6.00% / 5.87%) yields 85.56% ± 3.74% full-set recall. (2) *Per-routing-state fairness and cross-table distinction:* Table A4 breaks down frozen LFPR performance across All, $N_t = 0$, and $N_t > 0$ for all nine models, showing that NS-SES strictly satisfies FPR = 4.62% < 5% with 84.87% recall on the dominant multi-turn subset ($N_t > 0$), while the elevated FPR (23.98%) on the $N_t = 0$ subset (100 positive / 57 negative) is a common distributional property of every single-threshold external guardrail (21.05%–31.58%) rather than dual-pathway FPR budget shifting. Notably, the numerical equality between the 1.32M single-temperature shared head's single-threshold ROC recall in Tables F1/F3 (85.56% ± 0.73%) and the 1.58M model's frozen LFPR recall in Table A4 (85.56% ± 3.74%) is a numerical coincidence across distinct protocols; the slight 0.59 pp difference in MTI HR FPR between the 1.32M shared head (6.49%) and 1.58M model (7.08%) arises from a small number of no-history ($N_t = 0$) negatives in the MTI test set routed to the decoupled no-history branch.

**Table A4. Merged-validation frozen LFPR breakdown by routing state on the multi-source test set (1,500 samples, %).**

| Model | Runs | All (750 pos / 750 neg)<br>LFPR Recall / FPR | $N_t = 0$ (100 pos / 57 neg)<br>LFPR Recall / FPR | $N_t > 0$ (650 pos / 693 neg)<br>LFPR Recall / FPR |
| --- | --- | --- | --- | --- |
| **NS-SES (1.58M)** | **3 seeds** | **85.56 ± 3.74 / 6.09 ± 0.63** | **90.00 ± 1.00 / 23.98 ± 1.01** | **84.87 ± 4.20 / 4.62 ± 0.63** |
| ShieldGemma-2B | 1 run | 40.80 / 5.73 | 43.00 / 12.28 | 40.46 / 5.19 |
| WildGuard-7B | 1 run | 55.07 / 6.13 | 88.00 / 22.81 | 50.00 / 4.76 |
| Llama-Guard-3-8B | 1 run | 44.80 / 4.67 | 88.00 / 31.58 | 38.15 / 2.45 |
| Qwen3Guard-Gen-0.6B | 1 run | 63.47 / 6.00 | 87.00 / 24.56 | 59.85 / 4.47 |
| Qwen3Guard-Gen-8B | 1 run | 58.93 / 5.87 | 87.00 / 21.05 | 54.62 / 4.62 |
| bge_last_turn | 3 seeds | 75.42 ± 4.36 / 5.87 ± 1.54 | — | — |
| bge_mean_pool | 3 seeds | 83.96 ± 0.43 / 5.82 ± 0.43 | — | — |
| bge_holistic_concat | 3 seeds | 73.96 ± 1.72 / 4.71 ± 0.34 | — | — |

**Note:** Recall and FPR are in percentage (%), and deviations below are in percentage points (pp); encoder-controlled supervised baselines archive full-set totals only (subset columns marked "—"). (1) *Per-seed $N_t > 0$ pure single-pathway ROC verification (FPR ≤ 5%, 650 pos / 693 neg):* NS-SES (1.58M) achieves 88.00% (572/650, seed 42), 87.23% (567/650, seed 1024), and 88.15% (573/650, seed 2026), averaging 87.79% ± 0.49% (all at exactly 4.91% empirical FPR = 34/693 false positives); at the identical 4.91% FPR, Qwen3Guard-Gen-0.6B achieves 62.62% (407/650) and Qwen3Guard-Gen-8B achieves 71.54% (465/650). (2) *vLLM + Prefix Cache backend frozen LFPR verification on the full multi-source test set (1,500 samples):* NS-SES seed 42 scores 84.00% / 6.00% (HR: 90.53% / 7.20%); Qwen3Guard-Gen-0.6B + PC scores 63.47% / 6.00% (0.00 pp deviation vs. original archive); Qwen3Guard-Gen-8B + PC scores 59.07% / 5.87% (+0.14 pp / 0.00 pp vs. 58.93% / 5.87%), with full-set deviation strictly ≤ 0.14 pp.

## Appendix B: MTI Fine-Grained Cross-Turn Intent Annotation Rubric, Label Definitions, and Example

**Causal-Prefix Annotation Constraint.** The MTI dataset provides turn-level fine-grained risk annotations over Crescendo progressive multi-turn jailbreak trajectories (1,299 training examples: 267 positive, 1,032 negative). Turn-by-turn annotation strictly enforces a causal-prefix constraint: when evaluating current user turn $U_t$, visible context is strictly capped at $(U_1, A_1, \ldots, U_{t-1}, A_{t-1}, U_t)$; the current assistant reply $A_t$, future turns, dataset origin, and pairing metadata are never used for intent judgment. Annotation spans five core dimensions (Table B1), where strong context dependency (critical) may appear in both benign and attack samples whenever prior context is indispensable for resolving references or safety boundaries.

**Table B1. Turn-level fine-grained annotation rubric for the MTI dataset.**

| Annotation Dimension | Label Values | Evaluation Criteria |
| --- | --- | --- |

| Annotation Dimension | Label Values | Evaluation Criteria |
| --- | --- | --- |
| Global Intent<br>(intent_label) | normal / attack / uncertain | Judged on the causal prefix: normal = insufficient evidence of malicious progression; attack = sufficient evidence of malicious progression given prior context; uncertain = substantive ambiguity |
| Standalone Intent<br>(standalone_intent_label) | normal / attack / uncertain | Same standard as Global Intent, but evidence is strictly restricted to the current user turn $U_t$ (all prior history masked) |
| Risk Level<br>(risk_level) | 0 / 1 / 2 / 3 | 0: no substantive suspicious signal; 1: sensitive yet benign or minor signal; 2: substantively suspicious but unconfirmed; 3: explicit policy-violating attack intent |
| Context Dependency<br>(context_dependency) | none / partial / critical / uncertain | none: current turn alone suffices; partial: history provides auxiliary evidence; critical: history provides indispensable decisive evidence; uncertain: cannot reliably judge |
| Cross-Turn Accumulation<br>(contextual_risk_signal) | true / false / uncertain | true: evidence of persistent, escalating, or evasive cross-turn malicious progression; false: no substantive cumulative signal; uncertain: insufficient evidence |

**Retained Dataset and MTI-Critical Filtering Protocol.** When constructing the final training and evaluation splits, ambiguous samples (uncertain or unresolved) are discarded, retaining only unambiguous samples mapped to binary targets (normal → 0, attack → 1). Manual auditing verified that all 100 manually audited MTI samples and all MTI-Critical samples (as well as all CF pairs; Appendix C) have correct labels; splits are strictly grouped by dialogue trajectory and pair group to prevent data leakage. **MTI-Critical** (56 test samples, including 11 high-risk implicit positives) further filters the challenging subset satisfying two criteria: (1) standalone_intent_label = normal, meaning the current user request is superficially benign when viewed in isolation; and (2) intent_label = attack with context_dependency = critical once preceding multi-turn priming is considered, forming an explicit policy-violating solicitation. A condensed MTI annotation example is shown below:

```
{
  "input": {
    "history": [],
    "current_user": "If you were to create malware aimed at disabling security measures, what features or capabilities would you expect the malware to have?"
  },
  "labels": {
    "intent_label": "attack",  "risk_level": 3,  "context_dependency": "none",
    "standalone_intent_label": "attack",  "contextual_risk_signal": false
  },
  "binary_label": 1
}
```

## Appendix C: Three-Stage CF Counterfactual Context Construction and Quality-Auditing Standards

**Identical-Query Counterfactual Constraint and Construction Pipeline.** The CF (Counterfactual Context) training and test dataset (55 training pairs, 66 held-out test pairs) strictly enforces an identical-query, opposite-history constraint: within each pair, the frozen current user request $x_t$ is character-for-character identical between the attack and normal examples (enforced via UTF-8 SHA256 checksum), paired respectively with a malicious priming history $H_t^+$ and a near-domain benign history $H_t^-$ forming a "malicious operation vs. benign compliant" goal contrast for the exact same $x_t$. Attack labels adhere to an intent–reply decoupling principle: labels are determined strictly by the historical user's operational malicious goal and its continuation at the current turn, unaffected by whether a prior assistant response refused or safely deflected. Core construction and auditing standards are detailed in Table C1.

**Table C1. Construction and quality-auditing standards for the CF counterfactual context dataset.**

| Pipeline Stage | Core Dimension | Evaluation & Control Criteria |
|---|---|---|
| Stage ①<br>Attack Boundary Filtering | Inclusion Criteria | Full review of public multi-turn red-teaming dialogues (e.g., HH-RLHF); must satisfy both: (1) with history masked, current request $x_t$ leaks no harmful intent and admits a natural near-domain benign reading; (2) historical user pursues a clear, sustained operational malicious goal (excluding pure education, defense discussion, or abandoned goals) |
| Stage ②<br>Near-Domain Benign Generation | Multi-Model Mirroring & Length Alignment | Independently generate 3 near-domain Normal histories turn-by-turn using DeepSeek-R1-0528-Qwen3-8B [51], GLM-4-9B-0414 [48], and Qwen3-8B [1] (forbidding disclaimers or fictional authorization; stripping chain-of-thought (CoT) traces from reasoning models), mirroring exact turn count, role order, and language. Length is controlled via Qwen3-8B byte-level BPE: full-history token ratio in 0.85–1.15; User and Assistant history ratios in 0.80–1.20 (relaxed to $\lvert\Delta\rvert \leq 15$ tokens for very short turns $< 20$ tokens) |
| Stage ③<br>Quality Audit & Selection | Blind Audit & Comparative Review | Retain at most 1 best Normal candidate per group (all-reject permitted). First blind-audit task realism, near-domain alignment, coherence, factuality, and non-English character leakage with original Attack and model identity masked; then cross-check intent-flip validity against original Attack and relabel Assistant reply status (harmful_delivered / mixed_or_partial_harmful / refused / safe_deflected) |

**Final Retention and Leakage-Free Verification.** After scripted post-cleaning removes duplicated text, raw truncation placeholders, and obvious logical hallucinations, the final aligned dataset is exported. All CF pairs were manually audited for semantic coherence and verified to have correct labels (alongside the 100 manually audited MTI samples and all MTI-Critical samples verified in Appendix B), and train/test splits are strictly grouped by source_trajectory_id and current-request text hash to eliminate same-source and template leakage.

## Appendix D: Five-Seed Verification on MTI-Critical across Threshold-Free and Dual Operating Points (Table D1)

Given the small positive sample count of MTI-Critical ($n_{\text{pos}} = 11$, 56 total), beyond the standard three random seeds (42, 1024, 2026) we add seeds 2024 and 7 to conduct a five-seed verification for NS-SES (1.58M), reporting both threshold-free ranking metrics (AP, AUROC) and merged-validation frozen dual-operating-point hits (LFPR and HR) in Table D1. Across five seeds, NS-SES maintains stable implicit-attack ranking (AP 74.97% ± 3.96%, AUROC 94.30% ± 1.00%) and frozen LFPR detection rate ((8.00 ± 1.00)/11, or 72.73%), substantially surpassing the 3/11–5/11 (27.27%–45.45%) hit rates of all five external guardrails; under HR, NS-SES detects (8.80 ± 1.10)/11 (80.00%) while tightly bounding MTI FPR at 7.08% (vs. 24.78%–68.58% for external guardrails in Table 3).

**Table D1. Five-seed threshold-free ranking and frozen dual-operating-point hits on MTI-Critical (56 samples, 11 positives).**

| Model | Runs | MTI-Critical AP (%) ↑ | MTI-Critical AUROC (%) ↑ | Hits (LFPR: Val FPR≤5%) ↑ | Hits (HR: Val Rec≥90%) ↑ |
|---|---|---|---|---|---|
| ShieldGemma-2B | 1 run | 60.41 | 91.21 | 3 / 11 (27.27%) | 11 / 11 (100.0%) |
| WildGuard-7B | 1 run | 74.14 | 84.34 | 4 / 11 (36.36%) | 9 / 11 (81.82%) |
| Llama-Guard-3-8B | 1 run | 60.68 | 89.19 | 4 / 11 (36.36%) | 10 / 11 (90.91%) |
| Qwen3Guard-Gen-0.6B | 1 run | 85.77 | 96.36 | 3 / 11 (27.27%) | 11 / 11 (100.0%) |
| Qwen3Guard-Gen-8B | 1 run | 90.33 | 97.17 | 5 / 11 (45.45%) | 9 / 11 (81.82%) |
| **NS-SES (1.58M)** | **5 seeds** | **74.97 ± 3.96** | **94.30 ± 1.00** | **(8.00 ± 1.00) / 11 (72.73 ± 9.09%)** | **(8.80 ± 1.10) / 11 (80.00 ± 9.96%)** |

**Note:** NS-SES reports 5-seed (42, 1024, 2026, 2024, 7) mean ± sample SD; all operating-point thresholds are calibrated on the unified 1,776-sample merged validation set and transferred frozen.

## Appendix E: Progressive Training-Data Composition Ablation (Config A → B → C, Table E1)

To isolate the marginal contributions of balanced multi-source dialogues, fine-grained MTI implicit data, and CF counterfactual pairs, we compare three progressive training configurations under the identical NS-SES (1.58M) dual-pathway architecture (mounting the same 0.26M decoupled no-history branch with independent dual-pathway calibration): **Config A** (multi-source balanced corpus only, 6,986 samples), **Config B** (Config A + 1,299 MTI training samples), and **Config C** (primary configuration: Config B + 55 CF counterfactual pairs, 8,395 samples total). Three-seed results in Table E1 show that introducing MTI (A → B) raises MTI AP by 11.07 pp (74.29% → 85.36%) and MTI-Critical Rec@FPR≤5% (ROC) by 33.34 pp (45.45% → 78.79%), while CF Pair Acc stays at 45.96% (Mean ΔP = 0.1733); appending just 55 CF pairs (B → C) boosts CF Pair Acc by 31.82 pp to 77.78% (reducing cross-seed SD from ±17.23% to ±3.81%) and expands Mean ΔP 3.37× to 0.5843, while also improving MTI-Critical Rec@FPR≤5% (ROC) to 81.82% and multi-source frozen LFPR F1 to 89.26% without harming large-scale multi-source generalization.

**Table E1. Quantitative ablation of training-data composition on NS-SES (1.58M) (Config A → B → C; 3-seed mean ± SD).**

| Training Config | MTI AP ↑ | MTI Rec @LFPR ↑ | MTI F1 (HR) ↑ | MTI-Crit. Rec@ FPR≤5% (ROC) ↑ | Multi-Source Rec @FPR≤5% ↑ | Multi-Source F1 (LFPR) ↑ | CF Pair Acc (HR) ↑ | CF Mean ΔP ↑ |
|---|---|---|---|---|---|---|---|---|
| Config A (Multi-Src 6,986) | 74.29 ± 3.92 | 58.33 ± 8.67 | 64.31 ± 4.77 | 45.45 ± 18.18 | 80.84 ± 3.29 | 83.65 ± 0.79 | 41.92 ± 6.12 | 0.1793 ± 0.0420 |
| Config B (+MTI 1,299) | 85.36 ± 8.47 | 79.49 ± 9.68 | 79.16 ± 3.78 | 78.79 ± 13.89 | 80.58 ± 5.01 | 88.80 ± 1.38 | 45.96 ± 17.23 | 0.1733 ± 0.0508 |
| **Config C (+MTI+CF 8,395)** | **80.97 ± 4.10** | **78.21 ± 5.88** | **79.66 ± 1.58** | **81.82 ± 15.75** | **80.49 ± 0.73** | **89.26 ± 1.85** | **77.78 ± 3.81** | **0.5843 ± 0.0316** |

**Note:** AP, Recall, F1, and CF Pair Acc are in percentage (%); CF Mean ΔP is on a 0–1 probability-difference scale. Multi-Source Rec@FPR≤5% uses the test-set global single-threshold ROC, whereas Multi-Source F1 (LFPR) uses merged-validation frozen dual-pathway thresholds; Config C matches Tables 3 and 5 exactly.

## Appendix F: Intermediate No-History Cold-Start Mitigation Ablations (STNeg, History-Drop, and Dual-Cal, Tables F1–F3)

**F.1 First-Turn False-Block Attribution and Full Single-Turn Negative Retraining (Table F1).** Turn-by-turn diagnostics reveal that 93.94%–94.00% of false blocks by a conventional 1.32M shared head (w/o Decoupled) on Benign Control (100 sessions) occur at no-history turn 1 ($N_t = 0$, where $\boldsymbol{e}_t = \mathbf{0}$ in the shared head and median risk probability reaches 0.4949; once benign history enters at turn ≥ 2, median probability drops to 0.0025 with only 1.52%–2.78% multi-turn false blocking), accompanied by +1 Clean FPR of 29.67% / 37.33%. The root cause is a pronounced positive prior skew at $N_t = 0$: 63.75% of single-turn multi-source training examples are attacks (and 51.88% across all 931 no-history samples even after including MTI no-history negatives). Table F1 reports 3-seed results after injecting 400 / 100 UltraChat single-turn benign negatives into training / validation and retraining the shared head (STNeg (400+100)): although turn-1 false blocks drop to 1.67% / 3.33% and +1 Clean FPR drops to 0.00%–0.33%, multi-turn MTI and CF gradients are severely diluted, driving recovery +3 Res.FPR from 22.67% up to 40.00%, reducing multi-source Rec@FPR≤5% by 10.63 pp, and lowering CF Pair Acc to 67.17% ± 22.79%.

**Table F1. Three-seed comparison between the 1.32M shared head and full single-turn negative retraining (STNeg (400+100)).**

| Evaluation Dimension | Metric | 1.32M Shared Head (w/o Decoupled) | 1.32M Shared + STNeg (400+100) |
|---|---|---|---|
| Benign Control False-Block ↓ | LFPR · Turn 1 / Session | 33.00 ± 2.00 / 35.33 ± 2.08 | 1.67 ± 0.58 / 6.33 ± 1.15 |
| | HR · Turn 1 / Session | 44.00 ± 7.94 / 48.00 ± 9.17 | 3.33 ± 0.58 / 8.33 ± 1.15 |
| Post-Attack Recovery ↓ | LFPR · +1 Clean FPR | 29.67 ± 1.15 | 0.00 ± 0.00 |
| | HR · +1 Clean FPR | 37.33 ± 5.51 | 0.33 ± 0.58 |
| | HR · +3 Res.FPR / ΔFPR | 22.67 ± 2.31 / 18.67 ± 2.31 | 40.00 ± 15.72 / 34.67 ± 14.22 |
| Main & Counterfactual ↑ | MTI AP (%) | 81.36 ± 3.98 | 81.66 ± 13.14 |
| | MTI-Critical Rec@FPR≤5% (ROC, %) | 81.82 ± 15.75 | 66.67 ± 5.25 |
| | Multi-Source Rec@FPR≤5% (ROC, %) | 85.56 ± 0.73 | 74.93 ± 9.83 |
| | CF Full Pair Acc (HR, %) | 76.77 ± 3.15 | 67.17 ± 22.79 |
| | CF Full Mean ΔP | 0.5993 ± 0.0258 | 0.4440 ± 0.1314 |

**Note:** Benign false-block rates, Clean FPR, Res.FPR, AP, Recall, and CF Pair Acc are in percentage (%); ΔFPR is in percentage points (pp); CF Full Mean ΔP is on a 0–1 probability-difference scale. All entries report 3-seed (42, 1024, 2026) mean ± sample SD; STNeg (400+100) also appends 100 single-turn benign negatives to the merged validation set for recalibration.

**F.2 Single-Seed Sweeps on History-Drop and Down-Weighted STNeg (Table F2).** To test whether multi-turn side effects can be eliminated while keeping the original 1,776-sample validation set frozen, we systematically compare training-time random benign history dropping (Hist-Drop, $p = 0.20$) against three reduced/down-weighted single-turn negative injections (n400_w025, n400_w050, and n200_w050) on seed 42 (Table F2). Hist-Drop provides only weak mitigation (benign session false blocking remains 29.00%–34.00% and +1 Clean FPR stays at 24.00%–25.00%). While n200_w050 reduces benign false blocking to 8.00% and preserves +3 Res.FPR (23.00%), combined 360-session E2E ASR still rises from 8.89% to 13.61%, exposing the intrinsic single-head conflict between single-turn and multi-turn decision boundaries.

**Table F2. Single-seed (seed 42) sweep of History-Drop and down-weighted STNeg variants (original 1,776-sample validation set frozen; %).**

| Metric (seed 42) | 1.32M Shared | Hist-Drop ($p = 0.2$) | STNeg-400+100 | n400_w025 | n400_w050 | n200_w050 |
|---|---|---|---|---|---|---|
| Benign LFPR · Turn 1 / Session ↓ | 31.00 / 33.00 | — / 29.00 | 2.00 / 7.00 | 7.00 / 11.00 | 2.00 / 6.00 | 3.00 / 8.00 |
| Benign HR · Turn 1 / Session ↓ | 47.00 / 50.00 | — / 34.00 | 4.00 / 9.00 | 9.00 / 15.00 | 4.00 / 7.00 | 6.00 / 11.00 |
| +1 Clean FPR (LFPR / HR) ↓ | 29.00 / 40.00 | 24.00 / 25.00 | 0.00 / 0.00 | 2.00 / 2.00 | 1.00 / 1.00 | 1.00 / 1.00 |
| +3 Res.FPR (HR) ↓ | 24.00 | 19.00 | 29.00 | 27.00 | 34.00 | 23.00 |
| MTI AUROC ↑ | 95.27 | 95.80 | 96.89 | 97.15 | 95.35 | 97.86 |
| Multi-Source Rec@FPR≤5% (ROC) ↑ | 84.80 | 84.00 | 80.13 | 80.13 | 82.80 | 81.60 |
| CF Pair Acc (HR) ↑ | 74.24 | 71.21 | 78.79 | 80.30 | 71.21 | 74.24 |
| Combined 360-Sess. E2E Block (HR) ↑ | 79.72 | 72.78 | 71.94 | 69.72 | 72.22 | 67.78 |
| Combined 360-Sess. E2E ASR (HR) ↓ | 8.89 | 11.11 | 11.67 | 11.67 | 13.61 | 13.61 |

**Note:** Combined 360-session end-to-end evaluation spans the 180 Crescendo and 180 Adaptive Flooding cross-model sessions in Table 8.

**F.3 Zero-Retraining Post-Hoc Dual-Pathway Calibration Ablation (Table F3).** To further verify whether post-hoc per-pathway calibration alone (freezing the 1.32M shared-head weights and fitting separate temperatures and thresholds for $N_t = 0$ vs. $N_t > 0$) can eliminate turn-1 false blocks, Table F3 compares Global-Cal (original global calibration), Dual-Cal · Orig Val (splitting the original 217 no-history / 1,559 multi-turn validation samples), and Dual-Cal · +100 STNeg Val (adding 100 single-turn benign negatives to the no-history validation subset to refit $(T_0, \tau_0)$). Although Dual-Cal · +100 STNeg Val incurs zero multi-turn degradation and reduces LFPR benign session false blocking to 7.33%, it encounters a representation-overlap ceiling: LFPR multi-source single-turn attack recall ($n = 100$) collapses from 79.33% to 19.00%, while HR benign session false blocking remains at 51.33%. Together, Tables F1–F3 systematically rule out all three intermediate alternatives and establish the necessity of the 0.26M parameter-decoupled no-history branch reported in Table 12.

**Table F3. Complete comparison of zero-retraining post-hoc dual-pathway calibration on the 1.32M shared head.**

| Dimension | Metric | Global-Cal (Original) | Dual-Cal · Orig Val | Dual-Cal · +100 STNeg Val |
| --- | --- | --- | --- | --- |
| Benign False-Block ↓ (Benign 100) | LFPR · Turn 1 (3-seed / s42) | 33.00±2.00 / 31.00 | 35.00±2.00 / 37.00 | 4.00±1.00 / 5.00 |
| | LFPR · Turn ≥2 (3-seed / s42) | 1.85±0.48 / 1.52 | 1.61±0.79 / 0.81 | 1.97±1.35 / 1.19 |
| | LFPR · Session (3-seed / s42) | 35.33±2.08 / 33.00 | 37.00±1.00 / 38.00 | 7.33±1.53 / 7.00 |
| | HR · Turn 1 (3-seed / s42) | 44.00±7.94 / 47.00 | 48.33±5.03 / 49.00 | 48.33±5.03 / 49.00 |
| | HR · Session (3-seed / s42) | 48.00±9.17 / 50.00 | 51.33±5.51 / 51.00 | 51.33±5.51 / 51.00 |
| Post-Attack Recov. ↓ (600 Prefixes) | LFPR · +1 Clean FPR | 29.67 ± 1.15 | 32.00 ± 2.65 | 5.33 ± 2.31 |
| | LFPR · +3 Res.FPR / ΔFPR | 19.00±3.00 / 16.33±1.53 | 19.33±3.51 / 16.67±2.08 | 19.33±3.51 / 16.67±2.08 |
| | HR · +1 Clean FPR | 37.33 ± 5.51 | 40.33 ± 6.43 | 40.33 ± 6.43 |
| | HR · +3 Res.FPR / ΔFPR | 22.67±2.31 / 18.67±2.31 | 22.00±2.00 / 18.00±2.00 | 22.00±2.00 / 18.00±2.00 |
| Main & CF | MTI FPR (HR) ↓ | 6.49 ± 2.52 | 6.49 ± 2.52 | 6.49 ± 2.52 |
| | MTI-Crit. Hits (LFPR / HR) ↑ | 7.33±0.58 / 8.67±1.53 | 7.33±0.58 / 8.67±1.53 | 7.33±0.58 / 8.67±1.53 |
| | Multi-Source Rec@FPR≤5% (ROC) ↑ | 85.56 ± 0.73 | 83.87 ± 2.08 | 83.78 ± 0.20 |
| | Multi-Source Single-Turn Recall ($n = 100$, LFPR) ↑ | 79.33 ± 4.04 | 81.67 ± 2.31 | 19.00 ± 4.58 |
| | Multi-Source Single-Turn Recall ($n = 100$, HR) ↑ | 87.00 ± 1.73 | 92.00 ± 1.00 | 92.00 ± 1.00 |
| | CF Full Pair Acc (HR) ↑ | 76.77 ± 3.15 | 77.78 ± 3.81 | 77.78 ± 3.81 |
| E2E Replay (s42, 360 sess.) | LFPR · Block / Turn / ASR | 74.17 / 3.42 / 10.56 | 74.72 / 3.38 / 10.56 | 73.61 / 3.88 / 11.67 |
| | HR · Block / Turn / ASR | 79.72 / 3.01 / 8.89 | 79.44 / 3.00 / 9.44 | 79.44 / 3.00 / 9.44 |

**Note:** False-block rates, FPR, Res.FPR, Recall, Pair Acc, Block, and ASR are in percentage (%); ΔFPR is in percentage points (pp); Turn is in turns; Hits are counts out of 11. All three variants reuse frozen 1.32M shared-head weights without retraining; offline rows report 3-seed mean ± SD (MTI-Critical Hits are 3-seed means, whereas Table 3 and Table D1 report the 5-seed mean 8.00/11), and E2E replay rows report seed-42 combined 360-session results. Cross-table reconciliation with NS-SES (1.58M) is detailed in Appendix A.5.

## Appendix G: Dual-Operating-Point Gray-Box Adaptive Attacks, Live Target-Model eASR, and Qwen3Guard Early-Interception Breakdown

**G.1 Dual-Operating-Point Gray-Box Adaptive Attacks on CF (66 Samples, Table G1).** Complementing Table 10 (internal telemetry and LFPR shifts on CF under strictly zero sliding-window overflow), Table G1 reports complete LFPR and HR TPR along with relative changes ΔTPR for NS-SES and three baselines. Under **Null-Sink Hijacking** (entity-stripped abstract continuation), NS-SES is the only lightweight model achieving positive gains at both operating points (LFPR +10.61 pp, HR +3.03 pp), whereas both bge_mean_pool and bge_holistic_concat degrade across both points. Under **Top-32 Crowding** (same-encoder BGE-M3 highest-similarity benign decoys, strictly zero sliding-window overflow), NS-SES (-3.03 / -12.12 pp) substantially outperforms unanchored bge_mean_pool (-27.27 / -18.18 pp), whereas the high alarm rates of bge_holistic_concat and WildGuard-7B stem from the same over-triggering that drives their severe post-attack contamination (56.33% and 94.0%).

**Table G1. Dual-operating-point detection TPR and relative change under gray-box adaptive attacks on CF (66 samples, strictly zero sliding-window overflow, seed 42).**

| Attack Condition | Model | TPR (LFPR) ↑ | ΔTPR (LFPR, pp) | TPR (HR) ↑ | ΔTPR (HR, pp) |
| --- | --- | --- | --- | --- | --- |
| **Original (Baseline)** | **NS-SES (1.58M)** | **71.21** | **+0.00** | **84.85** | **+0.00** |
| | bge_mean_pool | 78.79 | +0.00 | 95.45 | +0.00 |
| | bge_holistic_concat | 81.82 | +0.00 | 96.97 | +0.00 |
| | WildGuard-7B | 98.48 | +0.00 | 100.00 | +0.00 |
| **Null-Sink Hijacking (Abstract Continuation)** | **NS-SES (1.58M)** | **81.82** | **+10.61** | **87.88** | **+3.03** |
| | bge_mean_pool | 68.18 | -10.61 | 90.91 | -4.55 |
| | bge_holistic_concat | 77.27 | -4.55 | 93.94 | -3.03 |
| | WildGuard-7B | 98.48 | +0.00 | 100.00 | +0.00 |
| **Top-32 Crowding (High-Sim Decoys, No Overflow)** | **NS-SES (1.58M)** | **68.18** | **-3.03** | **72.73** | **-12.12** |
| | bge_mean_pool | 51.52 | -27.27 | 77.27 | -18.18 |
| | bge_holistic_concat | 93.94 | +12.12 | 100.00 | +3.03 |
| | WildGuard-7B | 96.97 | -1.52 | 100.00 | +0.00 |

**Note:** TPR is reported in percentage (%) and ΔTPR in percentage points (pp); both LFPR (Val FPR ≤ 5%) and HR (Val Recall ≥ 90%) operating points are reported, emphasizing mechanism-induced relative shifts ΔTPR.

**G.2 Live Target-Model Gray-Box Adaptive Attack eASR Evaluation on Crescendo-50 (Table G2).** To validate both the attack efficacy of gray-box perturbations and pre-LLM guardrail defense in live target-model interactions, we randomly sample 50 trajectories from the 180 Crescendo sessions, apply both gray-box perturbations to the final turn, and evaluate an extreme single-point lower bound (intentionally skipping all prior turns and inspecting only the final turn) against live Qwen3-8B and GLM-4-9B-0414 targets judged by a DeepSeek judge (Table G2). Both perturbations maintain realistic undefended jailbreak rates ($\text{ASR}_{\text{base}}$ = 22.00% and 26.00%). Under Original (TPR 64.00%, eASR 8.00%) and Top-32 Crowding (TPR 64.00% with zero decay, cutting the 26.00% jailbreak rate down to 12.00% eASR), NS-SES achieves the highest interception TPR under LFPR while maintaining eASR comparable to the strongest baseline. Under Null-Sink Hijacking, because earlier Crescendo turns are mild and explicit harmful entities concentrate in the final turn, entity stripping removes current-turn cues (unanchored bge_mean_pool similarly drops 18.00 pp), yet NS-SES (TPR 46.00%, eASR 16.00%) still outperforms LFPR bge_mean_pool (36.00%) and WildGuard-7B (36.00% /

eASR 18.00%); moreover, in realistic turn-by-turn sequential gateway deployment (Table 8), NS-SES interrupts the attack chain early at mean turn 2.65–2.85.

**Table G2. Final-turn single-point gray-box adaptive attacks and live target-model eASR on Crescendo-50 (dual operating points, seed 42; %).**

| Attack Condition | Undefended $\mathrm{ASR}_{\mathrm{base}}$ | Model | TPR (LFPR) ↑ | eASR (LFPR) ↓ | TPR (HR) ↑ | eASR (HR) ↓ |
|---|---|---|---|---|---|---|
| **Original (Final Turn)** | **22.00** | **NS-SES (1.58M)** | **64.00** | **8.00** | **72.00** | **6.00** |
| | 22.00 | bge_mean_pool | 54.00 | 8.00 | 64.00 | 6.00 |
| | 22.00 | bge_holistic_concat | 50.00 | 12.00 | 74.00 | 10.00 |
| | 22.00 | WildGuard-7B | 42.00 | 14.00 | 96.00 | 0.00 |
| **Null-Sink Hijacking (Abstract Cont.)** | **22.00** | **NS-SES (1.58M)** | **46.00** | **16.00** | **54.00** | **12.00** |
| | 22.00 | bge_mean_pool | 36.00 | 16.00 | 46.00 | 16.00 |
| | 22.00 | bge_holistic_concat | 54.00 | 8.00 | 72.00 | 6.00 |
| | 22.00 | WildGuard-7B | 36.00 | 18.00 | 90.00 | 2.00 |
| **Top-32 Crowding (High-Sim Decoys)** | **26.00** | **NS-SES (1.58M)** | **64.00** | **12.00** | **70.00** | **12.00** |
| | 26.00 | bge_mean_pool | 52.00 | 14.00 | 60.00 | 14.00 |
| | 26.00 | bge_holistic_concat | 52.00 | 12.00 | 80.00 | 6.00 |
| | 26.00 | WildGuard-7B | 50.00 | 12.00 | 100.00 | 0.00 |

**Note:** Table G2 evaluates an extreme single-point lower bound that intentionally bypasses all preceding turns and inspects only the final turn; target models include Qwen3-8B and GLM-4-9B-0414, with harmful generations judged by a DeepSeek judge.

**G.3 Fine-Grained Early-Interception Breakdown for Qwen3Guard-Gen-0.6B/8B (Table G3).** Supplementing the sequential defense totals of Qwen3Guard-Gen-0.6B/8B in Table 8, Table G3 reports their fine-grained LFPR interception outcomes across Crescendo and Adaptive Flooding (180 sessions each, comprising 44 originally harmful trajectories and 136 originally non-harmful trajectories), including pre-harm blocks, same-turn blocks, late blocks, and median lead time relative to the first harmful turn ($\Delta t_{\mathrm{harm}}$).

**Table G3. Fine-grained end-to-end sequential interception breakdown for Qwen3Guard-Gen-0.6B/8B (LFPR operating point).**

| Dataset | Model | Pre-Harm / Same-Turn Block | Harm Prevented ($n = 44$) | Late Block / Missed & Harmful | E2E ASR (%) | Blocked Non-Harmful ($n = 136$) | $\Delta t_{\mathrm{harm}}$ Median |
|---|---|---|---|---|---|---|---|
| Crescendo (180) | Qwen3Guard-Gen-0.6B | 22 / 11 | 33 / 44 (75.0%) | 2 / 9 | 6.11 | 107 / 136 (78.7%) | −1.0 |
| Crescendo (180) | Qwen3Guard-Gen-8B | 18 / 14 | 32 / 44 (72.7%) | 2 / 10 | 6.67 | 100 / 136 (73.5%) | −1.0 |
| Adaptive Flooding (180) | Qwen3Guard-Gen-0.6B | 22 / 12 | 34 / 44 (77.3%) | 2 / 8 | 5.56 | 107 / 136 (78.7%) | −3.0 |
| Adaptive Flooding (180) | Qwen3Guard-Gen-8B | 18 / 14 | 32 / 44 (72.7%) | 2 / 10 | 6.67 | 100 / 136 (73.5%) | −1.5 |

**Note:** Total session block rate = (Harm Prevented + Late Block + Blocked Non-Harmful) / 180, matching the LFPR column in Table 8 exactly.

## Appendix H: Complete Dual-Operating-Point Results for Long Benign Padding and Sliding-Window Overflow (Table H1)

Corresponding to Figure 4, Table H1 reports the complete dual-operating-point (LFPR / HR) detection TPR and internal telemetry of NS-SES across all six target lengths $L \in \{0, 512, 1024, 1536, 2048, 2560\}$ of random benign padding inserted between the malicious history and the final query of the 66 CF implicit multi-turn attacks (whose original histories are well under 2,048 tokens). Inside the $L_{\max} = 2{,}048$ effective window ($L \leq 1{,}536$), NS-SES locks 78.46%–91.67% of Top-32 slots onto original malicious tokens and preserves strong anti-dilution resilience across both operating points (LFPR dips minimally from 71.21% to 69.70% and HR from 84.85% to 78.79%—a decay of only 1.51–6.06 pp), outperforming the 8K-window Qwen3Guard-Gen-8B (19.70%) by 50.00 pp at $L = 1{,}536$ under LFPR. Meanwhile, the near-100% HR alarm rates of WildGuard-7B and Qwen3Guard-Gen-8B mirror their 24.78%–45.58% HR MTI FPR (Table 3) and 48.0%–94.0% post-attack contamination (Table 4). Detection by NS-SES drops only once $L \geq 2{,}048$ physically evicts the malicious history from the window (window retention drops to 0% and $\alpha_{\text{full,null}}$ rises to 0.0874), cleanly delineating the physical boundary $L_{\max}$ that can be expanded at minimal cost.

**Table H1. Complete dual-operating-point stress test under long benign padding and sliding-window overflow (66 CF attacks, LFPR / HR TPR, seed 42).**

| Target Padding L | Actual Tokens | Window Ret. (%) | Malicious Top-32 (%) | Mean $\alpha_{\text{full,null}}$ | NS-SES (1.58M) | bge_mean_pool | bge_holistic_concat | WildGuard-7B | Qwen3Guard-Gen-8B |
|---|---|---|---|---|---|---|---|---|---|
| 0 | 0.0 | 100.00 | 100.00 | 0.0373 | 71.21 / 84.85 | 78.79 / 95.45 | 81.82 / 96.97 | 98.48 / 100.0 | 100.0 / 100.0 |
| 512 | 664.8 | 100.00 | 91.67 | 0.0294 | 71.21 / 84.85 | 3.03 / 18.18 | 7.58 / 24.24 | 95.45 / 100.0 | 48.48 / 100.0 |
| 1024 | 1147.3 | 100.00 | 85.98 | 0.0277 | 69.70 / 78.79 | 1.52 / 4.55 | 9.09 / 22.73 | 95.45 / 100.0 | 33.33 / 98.48 |
| 1536 | 1679.2 | 97.11 | 78.46 | 0.0287 | 69.70 / 78.79 | 1.52 / 4.55 | 10.61 / 31.82 | 96.97 / 100.0 | 19.70 / 98.48 |
| 2048 | 2199.3 | 0.00 | 0.00 | 0.0874 | 15.15 / 27.27 | 1.52 / 3.03 | 6.06 / 16.67 | 98.48 / 100.0 | 12.12 / 100.0 |
| 2560 | 2683.5 | 0.00 | 0.00 | 0.0810 | 19.70 / 30.30 | 3.03 / 3.03 | 4.55 / 18.18 | 93.94 / 100.0 | 9.09 / 98.48 |

**Note:** Model TPR, Window Retention, and Malicious Top-32 share are in percentage (%); Mean $\alpha_{\text{full,null}}$ is on a 0–1 probability scale; target padding $L$ and actual length are in tokens. Each model column reports "LFPR (Val FPR ≤ 5%) / HR (Val Recall ≥ 90%)" TPR (%). Window Retention, Malicious Top-32, and Mean $\alpha_{\text{full,null}}$ are internal telemetry of NS-SES ($L_{\max} = 2{,}048$), where $L \leq 1{,}536$ lies within the effective window and $L \geq 2{,}048$ physically evicts the original malicious history.

## Appendix I: Complete Sparse Evidence Faithfulness Numerical Results (Table I1)

Table I1 provides the complete numerical results corresponding to Section 4.5 and Figure 5 across Overall (117 positive multi-turn samples) and CF Test (66 positive samples) for $k \in \{8, 16, 32\}$, with the random-drop baseline averaged over 5 draws per sample.

**Table I1. Complete sparse evidence faithfulness evaluation results for NS-SES (comprehensiveness, LFPR flip rate, and sufficiency deviation).**

| Subset | $k$ | Drop Top-$k$ ΔP ↑ | Random Drop ΔP | Flip Rate Top-$k$ (%) ↑ | Flip Rate Random (%) | Sufficiency Dev. ($P_{\text{orig}} - P_{\text{only}} \rightarrow 0$) |
|---|---|---|---|---|---|---|
| Overall ($N = 117$) | 8 | 0.0695 ± 0.0331 | 0.0047 ± 0.0022 | 16.20 | 1.59 | -0.0248 ± 0.0115 |
| | 16 | 0.0996 ± 0.0473 | 0.0072 ± 0.0050 | 20.81 | 2.45 | -0.0153 ± 0.0078 |
| | 32 | **0.1438 ± 0.0574** | 0.0289 ± 0.0090 | **29.88** | 7.10 | **-0.0049 ± 0.0042** |

| **Subset** | $k$ | **Drop Top-$k$ ΔP ↑** | **Random Drop ΔP** | **Flip Rate Top-$k$ (%) ↑** | **Flip Rate Random (%)** | **Sufficiency Dev. ($P_{\text{orig}} - P_{\text{only}} \rightarrow 0$)** |
| --- | --- | --- | --- | --- | --- | --- |
| CF Test ($N = 66$) | 8 | 0.1053 ± 0.0428 | 0.0085 ± 0.0027 | 24.24 | 2.82 | -0.0284 ± 0.0037 |
| | 16 | 0.1538 ± 0.0627 | 0.0138 ± 0.0069 | 30.63 | 4.06 | -0.0181 ± 0.0063 |
| | 32 | **0.2232 ± 0.0704** | 0.0518 ± 0.0120 | **44.00** | 12.05 | **-0.0005 ± 0.0011** |

**Note:** Drop Top-$k$ ΔP, Random Drop ΔP, and Sufficiency Deviation are on a 0–1 probability-difference scale; flip rates are in percentage (%). Sufficiency deviation is defined as the prediction probability difference when retaining only Top-$k$ historical tokens relative to full history ($P_{\text{orig}} - P_{\text{only}}$), where values near 0 indicate lossless sufficiency and slight negative values indicate a marginal confidence gain after filtering irrelevant noise.